\documentclass[12pt]{article}
\usepackage[T1]{fontenc}
\usepackage[utf8]{inputenc}
\usepackage{amsthm}
\usepackage{newtxtext,newtxmath}
\usepackage{graphicx}
\usepackage[letterpaper,margin=1in]{geometry}
\renewenvironment{abstract}{\quotation}{\endquotation}
\date{}

\usepackage{scicite}
\usepackage{url}

\usepackage{xcolor,xurl}
\usepackage{tikz}
\usepackage{amsmath,bm}
\usepackage{algorithm,algpseudocode}
\usepackage{float,needspace,placeins}
\usepackage{caption}

\usepackage[hidelinks]{hyperref}

\newtheorem{theorem}{Theorem}
\long\def\comment#1{}
\def\scititle{Observation Norms Govern the Local Computability of Graph Diffusion}
\title{\bfseries \boldmath \scititle}
\author{
    \small Yichun Yang$^{1}$,
    Meihao Liao$^{2}$,
    Yueyang Pan$^{1}$,
    Guoren Wang$^{1}$, and
    Rong-Hua Li$^{1\ast}$\\[0.5ex]
    \small$^{1}$School of Computer Science and Technology, Beijing Institute of Technology, Beijing, China.\\
    \small$^{2}$Hong Kong Baptist University, Hong Kong.\\
    \small$^\ast$Corresponding author. Email: rhli@bit.edu.cn
}
\newcommand{\shorttitle}{Observation Norms and Graph Diffusion}

\usepackage{booktabs,array}

\newtheorem{appendixtheorem}{Theorem}[section]
\newtheorem{lemma}[appendixtheorem]{Lemma}
\newtheorem*{yaoprinciple}{Yao reduction}
\theoremstyle{remark}
\newtheorem{remark}[appendixtheorem]{Remark}
\theoremstyle{plain}

\newcommand{\siref}[1]{\ref{#1}}
\newcommand{\mainref}[1]{\ref{#1}}
\def\ScienceSubmission{}
\hypersetup{pdftitle={\scititle},pdfauthor={Yichun Yang, Meihao Liao, Yueyang Pan, Guoren Wang, Rong-Hua Li}}

\begin{document}
\begingroup
\captionsetup{font=small}
\renewcommand{\floatpagefraction}{0.85}
\setlength{\textfloatsep}{14pt plus 3pt minus 4pt}

\maketitle
\begin{center}
\small\textit{Research Article}\par
\vspace{0.25em}
\small\textbf{Short title.} \shorttitle
\end{center}

\begin{abstract}\bfseries\boldmath
Many scientific network states are defined by diffusion over an entire graph, although large networks may be accessible only through local probes. When does estimating such a state require global computation? For PageRank, we prove matching upper and lower bounds for general $\ell_p$ error in a local-access model. Three regimes emerge. At $p=1$, diffuse mass forces $\Omega(n)$ queries for constant-accuracy estimation. For $1<p<2$, the optimal complexity is $\Theta(\epsilon^{-p/(p-1)})$, independent of network size. For $p\ge2$, it is $\Theta(\epsilon^{-2})$. Simple random-walk sampling achieves these limits beyond $\ell_1$. The same exponents hold for personalized PageRank, heat-kernel diffusion and fixed-step Markov transitions, and experiments confirm the predicted transitions. Observation norms determine when graph diffusion is locally computable.
\end{abstract}

\ifdefined\ScienceSubmission
\noindent\textbf{Teaser:} How approximation error is measured determines whether global graph diffusion can be computed locally.
\fi

\section*{Introduction}\label{sec:introduction}

Many network quantities used in science are global by definition. Measures of influence, flow, exposure, and centrality often summarize interactions that propagate far beyond any locally inspected neighborhood~\cite{freeman1978,newman2010,barrat2004architecture,bartolucci2024distribution,bartolucci2023ranking}. Graph diffusion is a canonical example. PageRank, personalized PageRank, heat-kernel diffusion, and fixed-step Markov transitions assign scores by spreading mass through a network, so the resulting state may depend on paths and interactions across the entire graph~\cite{pagerank1998,jeh2003,chung2007,gleich2015pagerank}. This global definition supports a natural computational intuition: estimating a diffusion state accurately should require computation that grows with network size. The intuition is especially compelling for massive or partially observed graphs, where algorithms may have access only to local probes.

We show that the conclusion depends on how approximation error is observed. A diffusion vector often contains a small head of prominent coordinates and a long tail of weak coordinates. Under total absolute error ($\ell_1$), the tail remains collectively visible: many individually small entries can accumulate into a large discrepancy. Under an $\ell_p$ norm with $p>1$, the same coordinate errors are downweighted. The diffusion process has not changed, but the part of the state relevant to approximation has changed. The central question is therefore not only whether graph diffusion is globally defined, but whether the information visible under a chosen observation norm remains globally distributed.

We establish a local-access complexity theory for this question, with PageRank as the primary model. We consider a widely-used local access model \cite{bender2002testing,andersen2006, 10icslocalgraph, 18focslocalgraph, wang2024localpagerank} in which algorithms observe the graph through neighborhood probes, such as querying the outgoing degree of a vertex or one of its outgoing neighbors. Under this model, we prove matching upper and lower bounds for estimating PageRank under general $\ell_p$ error.

These bounds reveal a sharp computational phase transition with three regimes. At $p=1$, the diffuse tail cannot be ignored, and constant-accuracy estimation requires $\Omega(n)$ graph queries in the worst case. For fixed $1<p<2$ and sufficiently large graphs, the problem has size-independent optimal query complexity $\Theta\!\left(\epsilon^{-p/(p-1)}\right)$. For $p\ge2$, the transition reaches a localized plateau with optimal complexity $\Theta(\epsilon^{-2})$. Thus, moving beyond $\ell_1$ changes PageRank estimation from a globally-coupled task into a locally computable one.

The lower bounds follow from three graph constructions. In the $\ell_1$ regime, independent vertex pairs hide which vertex has higher PageRank. Each misidentified pair contributes $\Omega(1/n)$ absolute error, so sufficiently small constant error requires resolving most pairs and hence $\Omega(n)$ local queries.
In the critical regime $1<p<2$, $K$ star components concentrate  mass at independently chosen roots, with candidate-root gaps of $\Theta(1/K)$. Misidentifying a constant fraction of roots incurs $\Omega(K^{1/p-1})$ error. We choose $K=\Theta(\epsilon^{-p/(p-1)})$ so that $\epsilon$-accuracy requires identifying most roots, forcing $\Omega(K)$ queries. In the plateau regime $p\ge2$, a small bias in independent matching-edge orientations shifts a single PageRank coordinate. An $\epsilon$-accurate estimate distinguishes orientation probabilities separated by $\Theta(\epsilon)$, a testing task requiring $\Omega(\epsilon^{-2})$ observations. Since each local query reveals information about at most one hidden choice, these barriers apply to arbitrary randomized and adaptive estimators.

Surprisingly, a simple local random-walk sampling estimator \cite{avrachenkov2007montecarlo} matches these lower bounds for $p>1$. To generate one sample, start at a uniformly sampled vertex and run a random walk, stopping with the teleportation probability before each transition. The terminal vertex is an exact sample from the PageRank distribution. Repeating this experiment independently and taking the empirical distribution of terminal vertices yields an estimator that attains the optimal query complexity in both the critical and plateau regimes.

The same principle extends beyond global PageRank. We prove analogous bounds for personalized PageRank, heat-kernel diffusion, and Markov transitions of fixed length at least two. These processes use different diffusion kernels and generate local samples in different ways, but under fixed nondegenerate parameters they share the same critical exponents: a linear barrier at $\ell_1$, a critical regime $\Theta(\epsilon^{-p/(p-1)})$ for $1<p<2$, and a localized plateau $\Theta(\epsilon^{-2})$ for $p\ge2$. This is the sense in which the phenomenon is universal: within this class of graph diffusion processes and this local access model, the computational transition is governed by the observation norm rather than by the analytic form of a particular diffusion kernel.

Experiments on real and synthetic networks complement this analysis by examining runtime and estimator support across observation norms, target accuracies, and network sizes, together with comparisons across diffusion models. They connect the complexity classification to the behavior of local estimation on concrete network instances.

\section*{Results} \label{sec:results}
\subsection*{PageRank and local query model} \label{subsec:problem}
Let $G=(V,E)$ be a directed, unweighted graph without parallel edges, with $n=|V|$ vertices. For each vertex $u\in V$, let $d_{\mathrm{out}}(u)$ denote its out-degree, and assume $d_{\mathrm{out}}(u)\ge 1$ to exclude sinks. Self-loops are allowed. Throughout the main results, the teleportation probability $\alpha\in(0,1)$ is fixed. We use column vectors and the column-stochastic convention: the PageRank vector $\pi\in\mathbb{R}^n$ satisfies
\begin{equation} \label{eq:pagerank}
\bm{\pi}=\alpha\frac{\mathbf{1}}{n}+(1-\alpha)P\bm{\pi},
\end{equation}
where $P$ is the random-walk transition matrix with $P_{vu}=1/d_{\mathrm{out}}(u)$ for each directed edge $(u,v)\in E$ and $P_{vu}=0$ otherwise; $\mathbf{1}$ denotes the all-ones vector in $\mathbb{R}^n$. Equivalently,
\begin{equation}
\bm{\pi}=\alpha\sum_{\ell=0}^{\infty}(1-\alpha)^\ell P^\ell \frac{\mathbf{1}}{n}.
\end{equation}
Thus, PageRank is the terminal distribution of a walk that starts at a uniformly sampled vertex and, before each transition, stops with probability $\alpha$; otherwise, it follows a uniformly sampled outgoing edge.  Throughout this paper, we write $\bm{\pi}$ for the PageRank vector and $\pi(v)$ for its coordinate at vertex $v$; the same convention applies to an estimate $\hat{\bm{\pi}}$.

We measure the computational cost in the standard local-access model~\cite{bender2002testing,andersen2006, 10icslocalgraph, 18focslocalgraph, wang2024localpagerank}. The primitive operations are: (i) sample a vertex uniformly from $V$; (ii) query $d_{\mathrm{out}}(u)$; and (iii) query the $i$th outgoing neighbor of $u$. Vertex labels and $n$ are known, and each primitive has unit cost. The random-walk sampler uses only this forward interface; the lower bounds remain valid even when in-degrees and indexed in-neighbors are also available. A terminated walk has expected length $O(1/\alpha)=O(1)$ for fixed $\alpha$, thus its expected query cost is constant. Given an error tolerance $\epsilon>0$ and an observation norm $\ell_p$, the objective is to produce an estimate $\hat{\bm{\pi}}$, represented by a sparse dictionary or an equivalent implicit description that does not require further graph access, such that $\|\hat{\bm{\pi}}-\bm{\pi}\|_p\le\epsilon$ with constant success probability. The omitted dictionary entries are interpreted as zero. For finite $p\ge1$, $\|z\|_p=(\sum_v|z(v)|^p)^{1/p}$; $\|z\|_\infty=\max_v|z(v)|$. These are absolute unweighted norms: the error is neither divided by $n$ nor measured relative to $\|\bm{\pi}\|_p$. Thus, $\ell_1$ sums absolute errors, whereas $\ell_\infty$ controls the largest one. Complexity counts the expected number of local primitive queries. Writing all $n$ coordinates is not required: a sparse output is essential for a size-independent running time.

\subsection*{Observation norms determine two computational boundaries}
\label{subsec:phasediagram}
The main result separates dependence on network size from dependence on the required accuracy. Fix the teleportation probability $\alpha\in(0,1)$, and let $Q_p^*(n,\epsilon)$ denote the infimum of the worst-case expected query costs over all estimators that use the forward interface and satisfy
$\|\hat{\bm{\pi}}-\bm{\pi}\|_p\le\epsilon$ with probability at least $2/3$ on every $n$-vertex graph. The worst case ranges over input graphs and adjacency-list orders; the expectation is over the algorithm's internal randomness and sampling outcomes.

\comment{
\Needspace{25\baselineskip}
\begin{theorem}[Local-computability phase diagram]
\label{thm:phase}
For $p=1$ and every sufficiently small fixed tolerance $\epsilon_0>0$,
\[
Q_1^*(n,\epsilon_0)=\Theta(n).
\]
For each fixed $1<p\le\infty$, sufficiently small
$\epsilon>0$, and sufficiently large $n$ relative to $\epsilon$,
\[
Q_p^*(n,\epsilon)=
\begin{cases}
\Theta\!\left(\epsilon^{-p/(p-1)}\right), & 1<p<2,\\[2pt]
\Theta(\epsilon^{-2}), & 2\le p\le\infty.
\end{cases}
\]
The upper bounds hold for every $n$. The matching lower bounds hold when $n\ge\epsilon^{-p/(p-1)}$ for $1<p<2$, and when $n\ge C_\alpha\epsilon^{-2}$ for $p\ge2$, for a sufficiently large constant $C_\alpha$. The implicit constants may depend on $p$ and $\alpha$, and, in the fixed-tolerance statement, on $\epsilon_0$.
\end{theorem}
}

\begin{theorem}[Local-computability phase diagram]
\label{thm:phase}
For $p=1$ at a sufficiently small fixed tolerance $\epsilon_0>0$ and for sufficiently large $n$,
\[
Q_1^*(n,\epsilon_0)=\Theta(n).
\]
For fixed $1<p\le\infty$, sufficiently small $\epsilon>0$, and $n$ sufficiently large relative to $\epsilon$ (as specified below Theorem~\ref{thm:lowerbound}),
\[
Q_p^*(n,\epsilon)=
\begin{cases}
\Theta\!\left(\epsilon^{-p/(p-1)}\right), & 1<p<2,\\[2pt]
\Theta(\epsilon^{-2}), & 2\le p\le\infty.
\end{cases}
\]
\end{theorem}

Theorem~\ref{thm:phase} combines Theorems~\ref{thm:lowerbound} and~\ref{thm:upper_phase} with the expected-cost reduction in section~\siref{sec:si_randomness}. Note that Theorem~\ref{thm:phase} identifies two computational boundaries. At $p=1$, any PageRank estimator requires a number of queries proportional to network size. For every fixed $p>1$, however, the target accuracy can be attained on every graph with an expected query bound independent of $n$. A second boundary occurs at $p=2$: the optimal accuracy exponent $p/(p-1)$ diverges as $p\rightarrow1$, decreases to $2$ at $p=2$, and remains $2$ through $p=\infty$. Thus, the observation norm determines both whether PageRank admits size-independent
approximation and how its optimal query cost grows as the error tolerance decreases.

To understand the first boundary, distinguish the number of coordinates needed for an accurate approximation from the queries needed to compute it. Suppose first that the true PageRank vector $\pi$ is known. For a threshold $\eta>0$, define $z(v)=\pi(v)$ when $\pi(v)>\eta$ and $z(v)=0$ otherwise. Only the discarded coordinates contribute to the error. For $p>1$, each satisfies $\pi(v)^p\le\eta^{p-1}\pi(v)$, so
\begin{equation}\label{eq:tail-geometry}
\begin{aligned}
\|z-\pi\|_p^p
&=\sum_{v:\pi(v)\le\eta}\pi(v)^p\\
&\le\eta^{p-1}\sum_{v:\pi(v)\le\eta}\pi(v)
\le\eta^{p-1},
\end{aligned}
\end{equation}
where the last inequality uses $\sum_v\pi(v)=1$. Taking the $p$th root gives $\|z-\pi\|_p\le\eta^{(p-1)/p}$.
Choosing $\eta=\epsilon^{p/(p-1)}$ therefore ensures error at most $\epsilon$. Since each retained coordinate exceeds $\eta$ and their total mass is at most one,
\[
|\operatorname{supp}(z)|
\le\frac1\eta
=\epsilon^{-p/(p-1)}.
\]
Thus, the threshold controls both approximation error and support size, with bounds independent of $n$. At $p=1$, however, \eqref{eq:tail-geometry} bounds the discarded mass only by one, regardless of $\eta$: many individually small coordinates can still carry substantial total mass. We quantify this representation requirement by the effective support
\begin{equation}\label{eq:effective-support}
k_p(\epsilon)
=\min_z\bigl\{
|\operatorname{supp}(z)|:
\|z-\bm{\pi}\|_p\le\epsilon
\bigr\},
\end{equation}
where $\operatorname{supp}(z)$ is the set of nonzero coordinates. The minimization permits unnormalized
approximations: for $p>1$, a small $\ell_p$ tail error need not imply that little probability mass was discarded. Fig.~\ref{fig:main_localization} illustrates the change in effective support, and Fig.~\ref{fig:phase} shows the corresponding query bounds and the local-computability phase diagram.

\begin{figure}[!tbp]
    \centering
    \captionsetup{skip=3pt}
    \makebox[\linewidth][c]{%
        \includegraphics[width=0.45\linewidth]{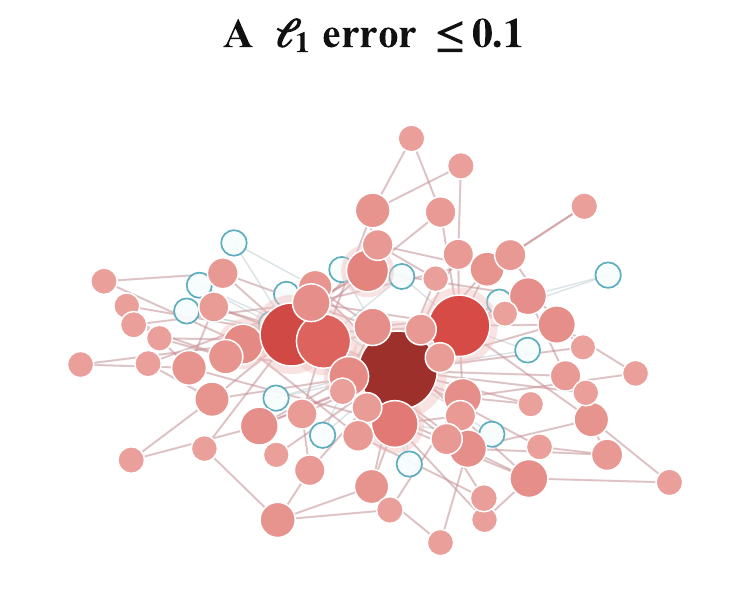}%
        \hspace{0.5em}%
        \includegraphics[width=0.45\linewidth]{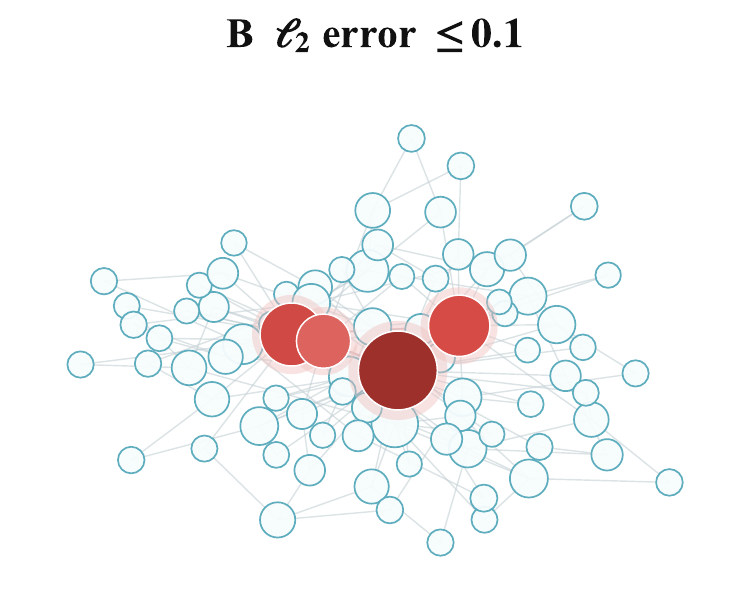}%
    }\par\vspace{8pt}
    \makebox[\linewidth][c]{%
        \includegraphics[width=0.45\linewidth]{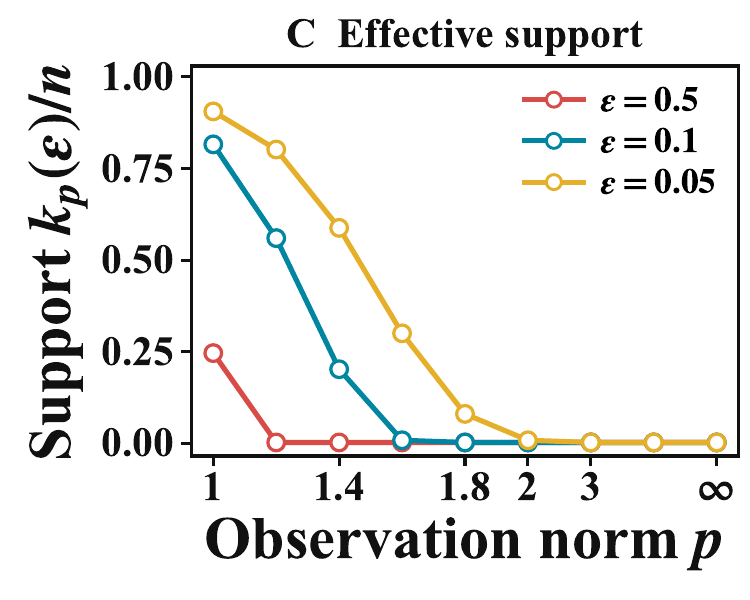}%
        \hspace{0.5em}%
        \includegraphics[width=0.45\linewidth]{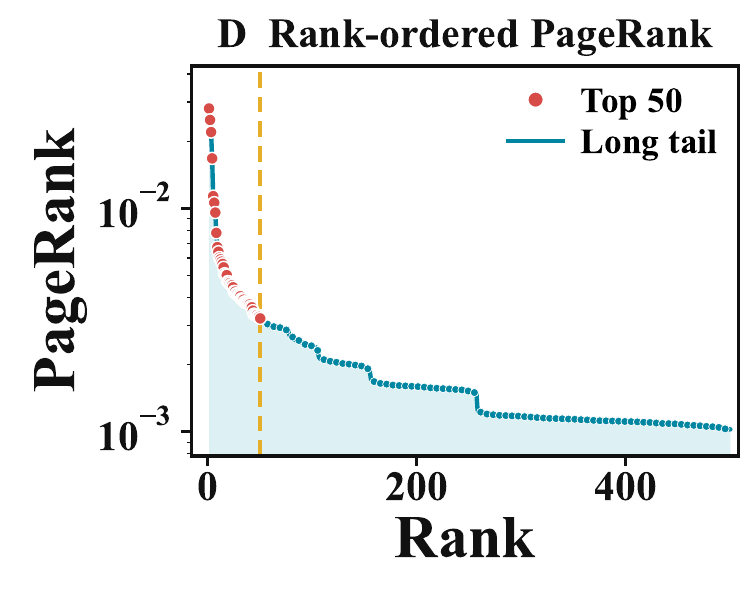}%
    }\par
    \caption{\textbf{Observation norm controls the effective support of the PageRank vector.} \textbf{(A and B)} Sparse approximations on the same 80-vertex Barab\'asi--Albert graph under $\ell_1$ and $\ell_2$ error. Retained vertices are red; omitted vertices are blue-outlined. Node area and red saturation encode PageRank magnitude. At the illustrated tolerance, $\ell_1$ requires retaining many more vertices. \textbf{(C)} Effective-support fraction for increasing $p$, with a one-coordinate plotting floor: $\max\{1,k_p(\epsilon)\}/n$, where $k_p$ is defined in \eqref{eq:effective-support}. \textbf{(D)} Rank-ordered PageRank on a 500-vertex Barab\'asi--Albert graph. The heavy head and diffuse tail illustrate why changing the norm changes which coordinates must be represented. The underlying PageRank vector is unchanged.}
    \label{fig:main_localization}
    \vspace{-0.3cm}
\end{figure}
\begin{figure}[!tbp]
    \centering
    \includegraphics[width=0.82\linewidth]{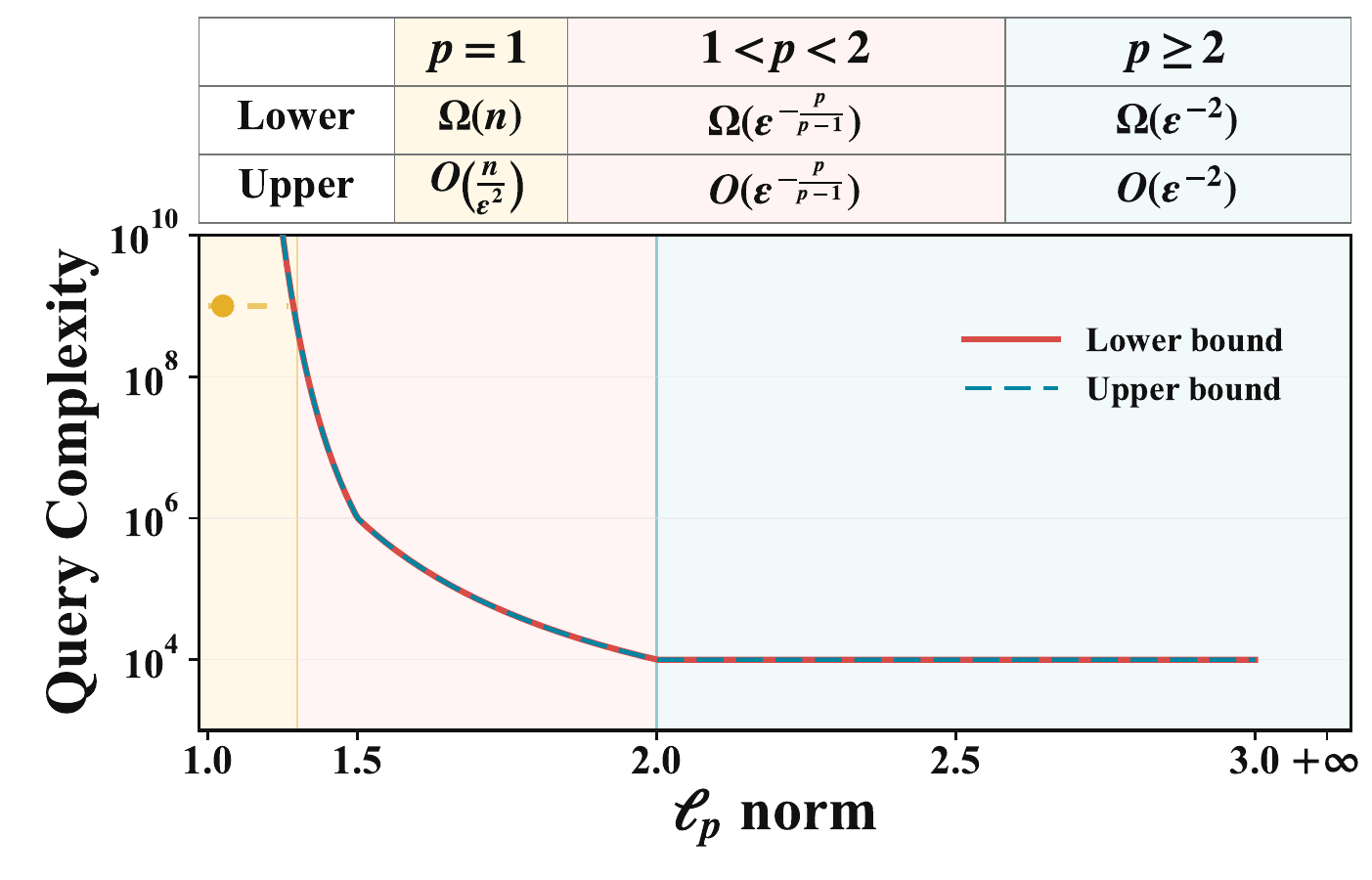} \vspace{-0.25cm}
    \caption{\textbf{Local-computability phase diagram for PageRank estimation.} The observation norm $\ell_p$ determines three regimes: a linear regime at $p=1$, a critical regime for $1<p<2$, and a localized plateau for $2\le p\le\infty$. At $p=1$, the $\Omega(n)$ lower bound and $O(n\epsilon^{-2})$ upper bound match in their dependence on $n$ at fixed, sufficiently small error tolerance, yielding $\Theta(n)$ query complexity. For each fixed $p>1$, the upper bounds are independent of network size, and the optimal exponent of $\epsilon^{-1}$ is $p/(p-1)$ for $1<p<2$ and $2$ for $2\le p\le\infty$. The vertical scale is schematic, distinguishing asymptotic regimes rather than numerical query costs at a common finite $n$.}
    \vspace{-0.3cm}
    \label{fig:phase}
\end{figure}

The threshold argument establishes sparse representability when the true vector is known, but does not determine the query cost of finding an approximation. For $2<p<\infty$, the support bound $\epsilon^{-p/(p-1)}$ grows more slowly than $\epsilon^{-2}$ as $\epsilon\to0$, yet estimating even a single PageRank coordinate to error $\epsilon$ can require $\Omega(\epsilon^{-2})$ queries in the worst case. The same
gap persists at $p=\infty$: thresholding at $\epsilon$ gives error at most $\epsilon$ with at most $1/\epsilon$ nonzero coordinates, while the query lower bound remains $\Omega(\epsilon^{-2})$. We next establish these lower bounds through graph constructions that hide information every accurate PageRank estimator must recover.

\Needspace{17\baselineskip}
\subsection*{Fundamental lower bounds for PageRank computation}
\label{subsec:lowerbounds}
We establish lower bounds on the number of local queries required to approximate PageRank. Throughout, the teleportation probability $\alpha\in(0,1)$ is fixed, and the starting distribution is uniform. The argument below uses local degree and indexed neighbor queries on directed graphs. Query budgets are worst-case bounds over both inputs and internal randomness.

\Needspace{3\baselineskip}
\begin{theorem}[Lower bounds]\label{thm:lowerbound}
For every $p\ge1$, there exists $\epsilon_0=\epsilon_0(p,\alpha)>0$ such that, for every
$0<\epsilon\le\epsilon_0$ and all sufficiently large $n$, any randomized algorithm that, on every $n$-vertex input graph, outputs an estimate $\hat{\bm{\pi}}$ satisfying $\|\hat{\bm{\pi}}-\bm{\pi}\|_p\le\epsilon$ with probability at least $2/3$ requires, in the worst case,
\[
\begin{cases}
\Omega(n), & p=1,\\[2pt]
\Omega\!\left(\epsilon^{-p/(p-1)}\right), & 1<p<2,\\[2pt]
\Omega(\epsilon^{-2}), & p\ge2
\end{cases}
\]
local queries. The bounds hold even when in-neighbor queries are available.
\end{theorem}

For $1<p<2$, it suffices to take $n\ge\epsilon^{-p/(p-1)}$; for $p\ge2$, it suffices to take $n\ge C_\alpha\epsilon^{-2}$ for a sufficiently large constant $C_\alpha>0$. For $p=1$, the bound holds for all sufficiently large $n$ whenever $\epsilon\le(1-\alpha)/16$.

The proofs share a common reduction: any accurate PageRank estimate can be converted, without additional graph queries, into a solution to an inference problem encoded by the input graph. For $p<2$, this problem is to recover many independently chosen component types; for $p\ge2$, it is to distinguish two distributions of edge
orientations (Fig.~\ref{fig:lower_bound}). We then show that every algorithm with too few queries lacks the information needed for the corresponding task. Thus, the bounds apply to arbitrary estimators, not just algorithms that explicitly attempt to recover component types or edge orientations. In the deterministic reductions, randomness in uniform-vertex queries is fixed together with the algorithm's internal coins; these random tapes are independent of the hidden graph choices. Averaging over them recovers the randomized guarantee (section~\siref{sec:si_randomness}).

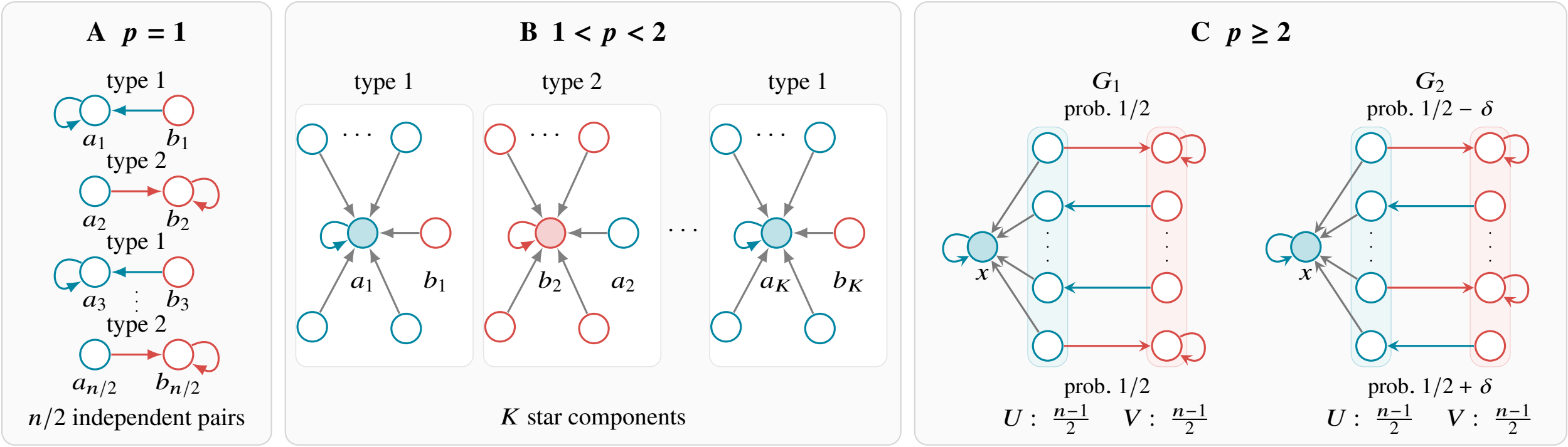
\begin{figure}[!tbp]
    \centering
    \captionsetup{skip=3pt}
    \resizebox{\linewidth}{!}{%
\begingroup
\definecolor{starblue}{HTML}{0186A2}%
\definecolor{starred}{HTML}{D84C47}%
\definecolor{panelborder}{HTML}{D6D6D6}%
\definecolor{panelfill}{HTML}{FAFAFA}%
\begin{tikzpicture}[
    x=1cm,y=1cm,
    font=\fontsize{8}{9.5}\selectfont\rmfamily,
    vertex/.style={
        circle,draw,fill=white,
        minimum size=3.4mm,
        inner sep=0pt,outer sep=0pt,
        line width=0.65pt
    },
    edge/.style={
        -latex,line width=0.65pt,
        shorten <=0.5pt,shorten >=0.5pt
    },
    medge/.style={
        ->,>=stealth,line width=0.65pt,
        shorten <=0.5pt,shorten >=0.5pt
    },
    textlabel/.style={
        inner sep=0pt,outer sep=0pt
    },
    paneltitle/.style={
        textlabel,
        font=\fontsize{9}{11}\selectfont
             \rmfamily\bfseries\boldmath
    },
    probability/.style={
        textlabel,
        font=\fontsize{7}{8.5}\selectfont\rmfamily
    },
    panel/.style={
        draw=panelborder,fill=panelfill,
        rounded corners=1.5mm,
        line width=0.45pt
    },
    component/.style={
        draw=black!10,fill=white,
        rounded corners=1.3mm,
        line width=0.35pt
    }
]
    \draw[panel] (0,0) rectangle (3.10,5.10);
    \draw[panel] (3.26,0) rectangle (10.34,5.10);
    \draw[panel] (10.50,0) rectangle (18.00,5.10);

    \node[paneltitle] at (1.55,4.73) {\textbf{A}\enspace $p=1$};
    \node[paneltitle] at (6.80,4.73) {\textbf{B}\enspace $1<p<2$};
    \node[paneltitle] at (14.25,4.73) {\textbf{C}\enspace $p\ge2$};

    %
    %
    \foreach \pair/\yy/\idx/\type in {
        1/3.85/1/1,
        2/2.92/2/2,
        3/1.99/3/1,
        4/1.04/{n/2}/2%
    } {
        \begin{scope}[shift={(0,\yy)}]
            \node[textlabel] at (1.55,0.33) {type \type};

            \node[vertex,draw=starblue]
                (A\pair) at (1.07,0) {};
            \node[vertex,draw=starred]
                (B\pair) at (2.03,0) {};

            \node[textlabel,anchor=base] at (1.07,-0.40)
                {$a_{\idx}$};
            \node[textlabel,anchor=base] at (2.03,-0.40)
                {$b_{\idx}$};

            \ifnum\type=1
                \draw[edge,draw=starblue]
                    (B\pair) -- (A\pair);
                \draw[edge,draw=starblue]
                    (A\pair.145)
                    .. controls (0.53,0.30)
                    and (0.53,-0.30)
                    .. (A\pair.215);
            \else
                \draw[edge,draw=starred]
                    (A\pair) -- (B\pair);
                \draw[edge,draw=starred]
                    (B\pair.35)
                    .. controls (2.57,0.30)
                    and (2.57,-0.30)
                    .. (B\pair.325);
            \fi
        \end{scope}
    }

    \foreach \yy in {1.54,1.65,1.76}
        \fill (1.55,\yy) circle[radius=0.30pt];

    \node[textlabel] at (1.55,0.30)
        {$n/2$ independent pairs};

    %
    \foreach
        \idx/\type/\dx/\rootname/\othername/\rootcolor/\othercolor
    in {
        1/1/4.15/a/b/starblue/starred,
        2/2/6.31/b/a/starred/starblue,
        K/1/8.91/a/b/starblue/starred%
    } {
        \begin{scope}[shift={(\dx,2.44)}]
            \draw[component]
                (-0.77,-1.54) rectangle (1.27,1.48);

            \node[textlabel] at (0.25,1.72)
                {type \type};

            \node[vertex,draw=\rootcolor,fill=\rootcolor!25]
                (R\idx) at (0,0) {};
            \node[vertex,draw=\othercolor]
                (O\idx) at (0.84,0) {};

            \foreach \j/\xx/\yy in {
                1/-0.58/1.08,
                2/0.50/1.10,
                3/-0.58/-1.08,
                4/0.50/-1.10%
            } {
                \node[vertex,draw=\rootcolor]
                    (L\idx-\j) at (\xx,\yy) {};
                \draw[edge,draw=gray]
                    (L\idx-\j) -- (R\idx);
            }

            \node[textlabel] at (-0.04,1.10) {$\cdots$};

            \draw[edge,draw=gray]
                (O\idx) -- (R\idx);

            \draw[edge,draw=\rootcolor]
                (R\idx.155)
                .. controls (-0.56,0.29)
                and (-0.56,-0.29)
                .. (R\idx.205);

            \node[textlabel,anchor=base] at (0,-0.63)
                {$\rootname_{\idx}$};
            \node[textlabel,anchor=base] at (0.84,-0.63)
                {$\othername_{\idx}$};
        \end{scope}
    }

    \node[textlabel] at (7.86,2.44) {$\cdots$};
    \node[textlabel] at (6.80,0.30) {$K$ star components};

    \foreach \g/\dx in {1/11.28,2/15.00} {
        \begin{scope}[shift={(\dx,0)}]
            \node[textlabel] at (1.435,4.18) {$G_{\g}$};

            \ifnum\g=1
                \node[probability] at (1.435,3.86)
                    {$\mathrm{prob.}\ 1/2$};
                \node[probability] at (1.435,0.66)
                    {$\mathrm{prob.}\ 1/2$};
            \else
                \node[probability] at (1.435,3.86)
                    {$\mathrm{prob.}\ 1/2-\delta$};
                \node[probability] at (1.435,0.66)
                    {$\mathrm{prob.}\ 1/2+\delta$};
            \fi

            \draw[
                draw=starblue!30,fill=starblue!7,
                rounded corners=1.5mm,line width=0.25pt
            ]
                (0.52,0.90) rectangle (0.98,3.66);

            \draw[
                draw=starred!30,fill=starred!7,
                rounded corners=1.5mm,line width=0.25pt
            ]
                (1.89,0.90) rectangle (2.35,3.66);

            \foreach \xx in {0.75,2.12}
                \foreach \yy in {2.12,2.28,2.44}
                    \fill (\xx,\yy) circle[radius=0.30pt];

            \node[vertex,draw=starblue,fill=starblue!25]
                (X\g) at (0,2.28) {};

            \foreach \k/\yy in {
                1/3.42,2/2.75,3/1.81,4/1.14%
            } {
                \node[vertex,draw=starblue]
                    (U\g-\k) at (0.75,\yy) {};
                \node[vertex,draw=starred]
                    (V\g-\k) at (2.12,\yy) {};

                \draw[medge,draw=black!53]
                    (U\g-\k) -- (X\g);
            }

            \ifnum\g=1
                \foreach \k in {1,4}
                    \draw[medge,draw=starred]
                        (U\g-\k) -- (V\g-\k);

                \foreach \k in {2,3}
                    \draw[medge,draw=starblue]
                        (V\g-\k) -- (U\g-\k);

                \foreach \k/\yy in {1/3.42,4/1.14}
                    \draw[medge,draw=starred]
                        (V\g-\k.35)
                        .. controls (2.64,{\yy+0.30})
                        and (2.64,{\yy-0.30})
                        .. (V\g-\k.325);
            \else
                \foreach \k in {1,3}
                    \draw[medge,draw=starred]
                        (U\g-\k) -- (V\g-\k);

                \foreach \k in {2,4}
                    \draw[medge,draw=starblue]
                        (V\g-\k) -- (U\g-\k);

                \foreach \k/\yy in {1/3.42,3/1.81}
                    \draw[medge,draw=starred]
                        (V\g-\k.35)
                        .. controls (2.64,{\yy+0.30})
                        and (2.64,{\yy-0.30})
                        .. (V\g-\k.325);
            \fi

            \draw[medge,draw=starblue]
                (X\g.145)
                .. controls (-0.54,2.58)
                and (-0.54,1.98)
                .. (X\g.215);

            \node[textlabel,anchor=north] at (0,2.025)
                {$x$};

            \node[textlabel] at (0.75,0.30)
                {$U:\ \frac{n-1}{2}$};
            \node[textlabel] at (2.12,0.30)
                {$V:\ \frac{n-1}{2}$};
        \end{scope}
    }
\end{tikzpicture}%
\endgroup}

    \caption{\textbf{Lower-bound constructions for PageRank computation.}
    \textbf{(A)} $p=1$: $\lfloor n/2\rfloor$ independent vertex pairs, each directed edge toward one self-loop root.
    \textbf{(B)} $1<p<2$: $K$ disconnected stars, each independently of type 1 or type 2 with probability $1/2$, with self-loop root $a_i$ or $b_i$, respectively.
    \textbf{(C)} $p\ge2$: the bipartite-matching constructions $G_1$ and $G_2$. The probability of orienting a matching edge from $V$ to $U$ is $1/2$ in $\mathcal G_1$ and $1/2+\delta$ in $\mathcal G_2$; vertices without outgoing edges receive self-loops.}
    \vspace{-0.5cm}
    \label{fig:lower_bound}
\end{figure}

\paragraph*{Linear barrier ($p=1$).}
Partition the graph into $\lfloor n/2\rfloor$ disjoint vertex pairs. An independent hidden bit selects which vertex in each pair is a self-loop root that absorbs mass from its partner (Fig.~\ref{fig:lower_bound}A). The PageRank gap within a pair is only $\Delta=2(1-\alpha)/n$, but each incorrect root prediction contributes at least $\Delta$ to the $\ell_1$ error. For even $n$, a successful estimate at the stated tolerance must therefore decode at least $15/16$ of the hidden bits; the same linear bound holds for odd $n$. Each local query, including an in-neighbor query, probes at most one pair. After too few queries, the untouched bits remain independent fair coins, so guessing them cannot meet the accuracy guarantee with constant probability.

\paragraph*{Critical regime ($1<p<2$).}
Spreading the bits over pairs with gaps of order $1/n$ now makes their combined $\ell_p$ effect too small. Instead, we use $K=\Theta(\epsilon^{-p/(p-1)})$ disjoint star components, each routing its mass to one of two candidate roots (Fig.~\ref{fig:lower_bound}B). The root gap grows to $\Theta(1/K)$. Misidentifying a constant fraction of roots incurs $\ell_p$ error $\Omega(K^{1/p-1})$; choosing the constant in $K$ sufficiently small forces an $\epsilon$-accurate estimate to identify at least $15K/16$ roots. A local query still probes at most one component, so achieving that accuracy requires $\Omega(K)$ queries.

\paragraph*{Localized plateau ($p\ge2$).}
The obstacle is now estimating one coordinate. We connect one side of a fixed matching of $m=\lfloor(n-1)/2\rfloor$ vertex pairs to a common absorbing vertex $x$ (Fig.~\ref{fig:lower_bound}C). Each matching edge independently points toward the path to $x$ with probability $1/2$ in $\mathcal G_1$ and $1/2+\delta$ in $\mathcal G_2$. The PageRank at $x$ is affine in the number of edges with that orientation, and its means under the two distributions are separated by $\Theta(\delta)$. With $\delta=\Theta(\epsilon)$ and $n$ large enough for concentration, an $\epsilon$-accurate estimate must distinguish the two biases. Each query reveals at most one orientation, even with reverse access, so testing requires $\Omega(\delta^{-2})=\Omega(\epsilon^{-2})$ queries. Complete proofs are in section~\siref{sec:si_pagerank_lower}.

\subsection*{Simple random-walk sampling attains the lower bounds}\label{subsec:algorithms}
Surprisingly, attaining the lower bounds for $p>1$ requires no complicated algorithm. We show that the simple random-walk endpoint estimator~\cite{avrachenkov2007montecarlo} already achieves the lower bounds. 

Each sample starts from a uniformly chosen vertex. At each step, the walk terminates with probability $\alpha$; otherwise, it follows a uniformly chosen outgoing edge. The terminal vertex is distributed exactly according to PageRank. After $t$ independent walks with endpoints $U_1,\ldots,U_t$, the estimator is their empirical distribution:
\[
\hat\pi(v)=\frac1t\sum_{j=1}^{t}\mathbf{1}\{U_j=v\}.
\]
Storing only the observed endpoints and their counts gives a sparse representation of this normalized estimate.

For $p=1$, standard Monte Carlo analysis gives an expected query cost of $O(n\epsilon^{-2})$~\cite{avrachenkov2007montecarlo}. At fixed error tolerance $\epsilon$, this is $O(n)$ and matches the linear lower bound. For every fixed $p>1$, the following theorem gives size-independent upper bounds that match the lower bounds in Theorem~\ref{thm:lowerbound}. 

\Needspace{10\baselineskip}
\begin{theorem}[Upper bounds]
\label{thm:upper_phase}
For every $p>1$ and $0<\epsilon\le1$, the random-walk endpoint estimator, with an appropriate number of independent samples, returns an estimate $\hat{\bm{\pi}}$ satisfying $\|\hat{\bm{\pi}}-\bm{\pi}\|_p\le\epsilon$ with probability at least $2/3$ on every $n$-vertex graph, using only forward queries and an expected query cost of
\[
\begin{cases}
O\!\left(\epsilon^{-p/(p-1)}\right), & 1<p<2,\\[2pt]
O(\epsilon^{-2}), & 2\le p\le\infty.
\end{cases}
\]
\end{theorem}

The size-independent bounds come from controlling the error by total probability mass rather than by the number of vertices. For $1<p<2$, split the coordinates at $\pi(v)=1/t$. A second-moment bound on the endpoint count below this threshold and Lyapunov's inequality above it both give a coordinatewise $p$th moment of order $\pi(v)t^{1-p}$. Summing over vertices gives $\mathbb{E}\|\hat{\bm{\pi}}-\bm{\pi}\|_p^p\le C_p t^{1-p}$, so Markov's inequality yields $t=O(\epsilon^{-p/(p-1)})$ samples.

For $2\le p\le\infty$, the $\ell_p$ error is bounded by the $\ell_2$ error. The mean squared $\ell_2$ error is $(1-\|\bm{\pi}\|_2^2)/t\le1/t$, so $t=O(\epsilon^{-2})$ suffices. Each sample costs $O(1/\alpha)$ forward queries in expectation. The full argument, including the explicit sample budgets, is in section~\siref{sec:si_pagerank_upper}.

\subsection*{A universal phase diagram for linear graph diffusion}
\label{subsec:universal}
The computational phase diagram extends beyond PageRank to a broad class of linear graph propagations. In particular, personalized PageRank (PPR), heat-kernel PageRank (HKPR), and fixed-step Markov transitions share both computational boundaries: a linear barrier at $p=1$ and a change in the optimal accuracy exponent at $p=2$. These processes use different diffusion rules, but the same observation norm imposes the
same asymptotic information requirements.

To state this universality precisely, consider
\begin{equation}\label{eq:linear-diffusion}
\bm{\mu}_{G,\mathbf{x}}
=\sum_{k=0}^{\infty}w_k\mathbf{P}^k\mathbf{x},
\qquad
w_k\ge0,\quad \sum_{k=0}^{\infty}w_k=1,
\end{equation}
where $\mathbf{P}$ is the column-stochastic transition matrix of a directed graph and $\mathbf{x}$ is a probability distribution over starting vertices. Equivalently, sample a walk length $L$ with $\Pr(L=k)=w_k$, start from $\mathbf{x}$, and take $L$ transitions. The resulting endpoint has distribution $\bm{\mu}_{G,\mathbf{x}}$. PPR~\cite{jeh2003,andersen2006} and HKPR~\cite{chung2007,kloster2014} correspond to geometric and Poisson walk lengths, respectively; fixed-step transitions use a deterministic length. Their diffusion vectors are $\bm{\pi}_s=\alpha\sum_{k=0}^{\infty}(1-\alpha)^k
  \mathbf{P}^k\mathbf{e}_s$, $\bm{\rho}_s=e^{-\tau(\mathbf{I}-\mathbf{P})}\mathbf{e}_s$, and $\mathbf{y}_{\ell}=\mathbf{P}^{\ell}\mathbf{x}$.
\comment{
\[
\begin{aligned}
\bm{\pi}_s
&=\alpha\sum_{k=0}^{\infty}(1-\alpha)^k
  \mathbf{P}^k\mathbf{e}_s,\\
\bm{\rho}_s
&=e^{-\tau(\mathbf{I}-\mathbf{P})}\mathbf{e}_s,\\
\mathbf{y}_{\ell}
&=\mathbf{P}^{\ell}\mathbf{x}.
\end{aligned}
\]
}
We use the same graph and local access models. The forward interface consists of out-degree and indexed out-neighbor queries, and independent samples from the source distribution $\mathbf{x}$ have unit cost. The source may be a single specified vertex.

\Needspace{13\baselineskip}
\begin{theorem}[Universality of the computational phase diagram]
\label{thm:universality}
Fix a samplable walk-length distribution $\mathbf{w}=(w_k)_{k\ge0}$ with finite mean and
$\Pr(L\ge2)>0$. Let $Q_{p,\mathbf{w}}^*(n,\epsilon)$ be the optimal worst-case expected query cost of estimating the propagation in \eqref{eq:linear-diffusion} to $\ell_p$ error at most $\epsilon$, with probability at least $2/3$ on every $n$-vertex graph and admissible source distribution. Then, for every fixed, sufficiently small $\epsilon_0>0$,
\[
Q_{1,\mathbf{w}}^*(n,\epsilon_0)=\Theta(n).
\]
For each fixed $1<p\le\infty$ and sufficiently small $\epsilon>0$, the following bounds hold whenever $n$ is at least a sufficiently large constant times the displayed power of $\epsilon^{-1}$:
\[
Q_{p,\mathbf{w}}^*(n,\epsilon)=
\begin{cases}
\Theta\!\left(\epsilon^{-p/(p-1)}\right), & 1<p<2,\\[2pt]
\Theta(\epsilon^{-2}), & 2\le p\le\infty.
\end{cases}
\]
\end{theorem}

\comment{
\Needspace{13\baselineskip}
\begin{theorem}[Universality of the computational phase diagram]
\label{thm:universality}
Fix a known, exactly samplable walk-length distribution $\mathbf{w}=(w_k)_{k\ge0}$, independently of $n$ and $\epsilon$, with finite mean and $\beta:=\Pr(L\ge2)>0$. Let $Q_{p,\mathbf{w}}^*(n,\epsilon)$ be the infimum of worst-case expected graph-query and source-sampling costs over forward-interface estimators of the diffusion in \eqref{eq:linear-diffusion} to $\ell_p$ error at most $\epsilon$, with probability at least $2/3$ on every $n$-vertex graph and admissible source distribution. Then, for every fixed $0<\epsilon_0\le\beta/16$ and all sufficiently large $n$,
\[
Q_{1,\mathbf{w}}^*(n,\epsilon_0)=\Theta(n).
\]
For each fixed $1<p\le\infty$, sufficiently small $\epsilon>0$, and sufficiently large $n$ relative to $\epsilon$,
\[
Q_{p,\mathbf{w}}^*(n,\epsilon)=
\begin{cases}
\Theta\!\left(\epsilon^{-p/(p-1)}\right), & 1<p<2,\\[2pt]
\Theta(\epsilon^{-2}), & 2\le p\le\infty.
\end{cases}
\]
The upper bounds hold for every $n$ and use only forward queries. For the lower bounds, it suffices that $n\ge A_{p,\mathbf{w}}\epsilon^{-p/(p-1)}$ for $1<p<2$ or $n\ge A_{p,\mathbf{w}}\epsilon^{-2}$ for $p\ge2$, for suitable positive constants. These lower bounds hold on graphs with $O(n)$ edges even for the same known source $\mathbf{e}_s$, and remain valid with reverse queries and free knowledge of the total edge count. The implicit constants may depend on $p$ and $\mathbf{w}$, and, at fixed tolerance, on $\epsilon_0$.
\end{theorem}
}

The theorem applies to PPR with any fixed $\alpha\in(0,1)$, HKPR with any fixed $\tau>0$, and Markov transitions with any fixed integer $\ell\ge2$. The common mechanism is the separation between endpoint generation and endpoint estimation. The upper bounds use the same empirical estimator, with expected sampling cost $O(1+\mathbb{E}(L))$ per endpoint. The lower bounds encode either many independent root choices or a small aggregate bias in a single-source diffusion. Every accurate estimate must resolve the encoded information, while each permitted local query reveals information about at most one hidden choice. The complete proof is given in section~\siref{sec:si_universality}. For fixed diffusion parameters, changing the walk-length distribution therefore changes the constants, but not the two boundaries or the optimal accuracy exponents.

\FloatBarrier
\subsection*{Experimental validation}
\label{subsec:exp}
We examine how the computational phase diagram is reflected in measured runtime, estimator support, and scaling with accuracy and network size. We first evaluate the endpoint estimator on five real-world networks---Facebook, Cora, DBLP, YouTube, and LiveJournal---covering both directed and undirected graphs and ranging from small benchmarks to networks with millions of edges. The median runtime across datasets decreases sharply through $1<p<2$ and levels off for $p\ge2$ (Fig.~\ref{fig:runtime_combined}A). Per-dataset runtime exhibits the same trends (fig.~\siref{fig:SI-runtime-datasets}). This runtime profile is consistent with the predicted critical regime and localized plateau, without changing the underlying sampling procedure. The estimator's support shows a corresponding change (fig.~\siref{fig:SI-support}).

\begin{figure}[!tbp]
    \centering
    \captionsetup{skip=3pt}
    \makebox[\linewidth][c]{%
        \includegraphics[width=0.43\linewidth]{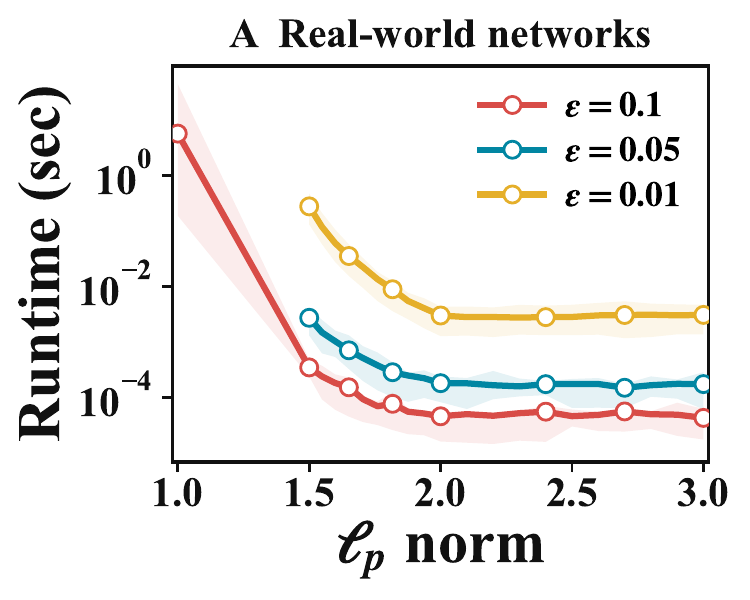}%
        \hspace{0.5em}%
        \includegraphics[width=0.43\linewidth]{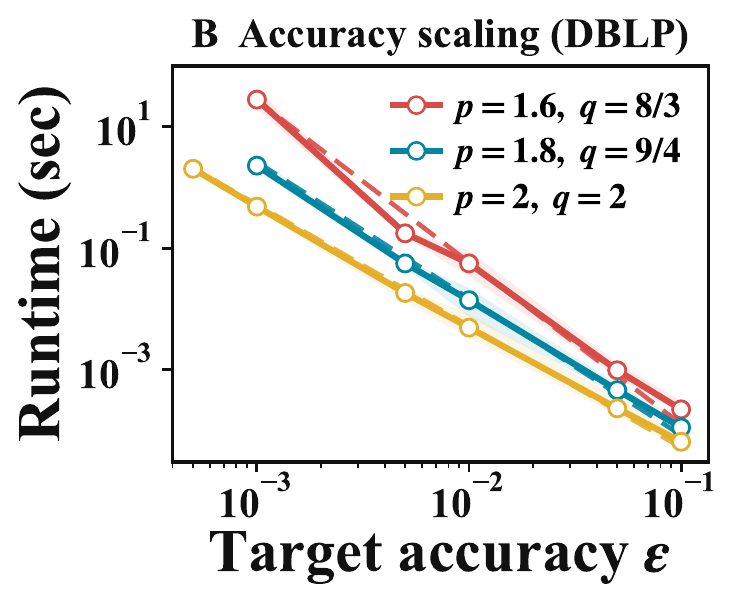}%
    }\par\vspace{8pt}
    \makebox[\linewidth][c]{%
        \includegraphics[width=0.43\linewidth]{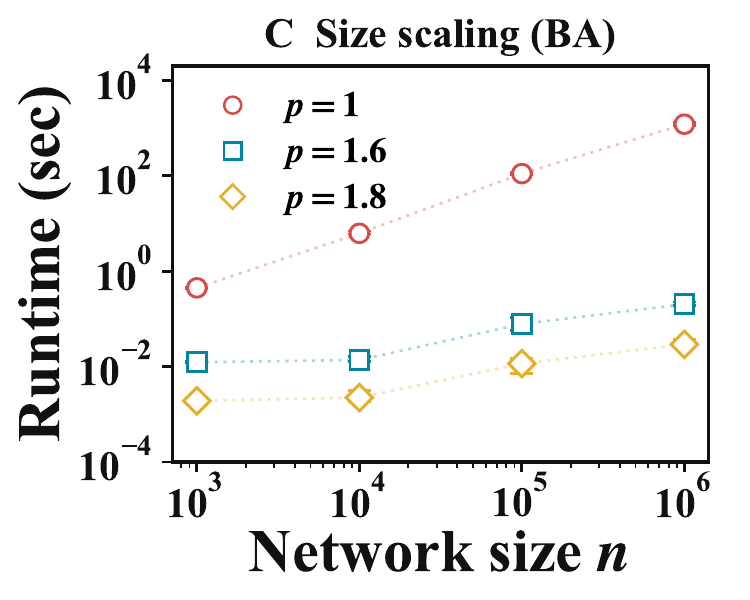}%
        \hspace{0.5em}%
        \includegraphics[width=0.43\linewidth]{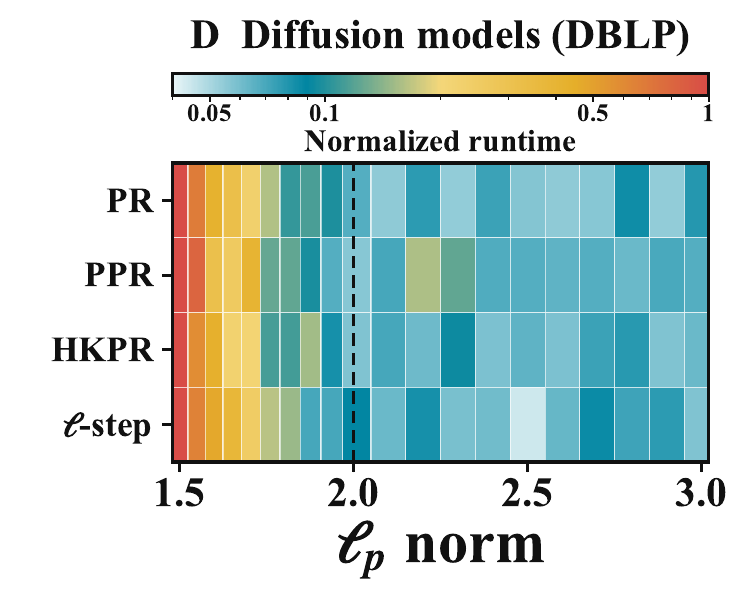}%
    }\par

    \caption{\textbf{Experimental validation of the computational phase diagram.}
    \textbf{(A)} Runtime versus the observation-norm parameter $p$ across five real-world networks: Facebook, Cora, DBLP, YouTube, and LiveJournal. Lines show the median across datasets, and shaded bands indicate the interquartile range. Runtime decreases sharply through the critical regime and levels off for $p\ge2$. \textbf{(B)} Runtime versus error tolerance $\epsilon$ on DBLP for $p=1.6$, $p=1.8$, and $p=2$. Solid curves show measured runtimes; same-color dashed lines provide the theoretical scaling guides $T\propto\epsilon^{-q}$, with $q=8/3$, $9/4$, and $2$, respectively. \textbf{(C)} Network-size dependence on synthetic Barab\'asi--Albert graphs at $\epsilon=0.01$. Points show measured runtimes, and vertical intervals indicate their observed ranges. Runtime grows approximately linearly with $n$ for $p=1$ and exhibits substantially weaker size dependence for the tested values $p>1$. \textbf{(D)} Comparison across graph diffusion models at $\epsilon=0.05$. Colors encode measured runtimes normalized at $p=1.5$. The dashed line marks $p=2$, highlighting the shared transition from the critical
    regime to a plateau.}
    \label{fig:runtime_combined}
    \vspace{-0.5cm}
\end{figure}


We next examine how runtime scales with the target error tolerance. On DBLP, we consider $p=1.6$, $p=1.8$, and $p=2$, spanning the critical regime and the onset of the plateau. The measured runtimes broadly follow the reference power laws $\epsilon^{-8/3}$, $\epsilon^{-9/4}$, and $\epsilon^{-2}$, respectively (Fig.~\ref{fig:runtime_combined}B). As $p$ approaches $2$, runtime becomes less sensitive to tightening the error tolerance, consistent with the decrease in the predicted accuracy exponent. The sampling budgets are prescribed according to the theoretical exponents (fig.~\siref{fig:SI-query}). These comparisons therefore assess how the resulting sampling workloads translate into runtime. The sufficient budgets, including the constants required for worst-case guarantees, are specified separately (eq.~\siref{eq:si_sufficient_budgets}). Similar results are also observed on YouTube (fig.~\siref{fig:SI-runtime-eps}).


To examine network-size dependence, we use synthetic Barab\'asi--Albert graphs~\cite{barabasi1999emergence}
with $n$ ranging from $10^3$ to $10^6$ at fixed target error tolerance $\epsilon=0.01$.
Fig.~\ref{fig:runtime_combined}C shows a clear contrast: runtime grows approximately linearly with $n$ for $p=1$, but increases much more slowly for $p=1.6$ and $p=1.8$ over the tested range. The supplementary BA experiments extend the range to $10^2$--$10^6$ (fig.~\siref{fig:SI-scaling-BA}). This contrast is consistent with the theoretical distinction between the linear barrier at $p=1$ and the size-independent sampling bounds for $p>1$. An analogous pattern on Erd\H{o}s--R\'enyi (ER) graphs over $10^2$--$10^6$ vertices shows that the observed contrast is not specific to the BA family (fig.~\siref{fig:SI-scaling-ER}). A complementary comparison with the power method, a global iterative baseline, shows that the endpoint estimator is faster at moderate $\ell_2$ error tolerances, whereas the power method becomes faster as the tolerance is tightened (fig.~\siref{fig:SI-baseline}).


Finally, we examine whether the same norm-dependent runtime pattern extends across diffusion models. At $\epsilon=0.05$, the normalized runtime of PageRank, personalized PageRank, heat-kernel PageRank, and fixed-step Markov transitions decrease sharply as $p$ increases through the critical regime and level off for $p\ge2$ (Fig.~\ref{fig:runtime_combined}D). This common pattern is consistent with the universality result in Theorem~\ref{thm:universality}, which establishes shared accuracy exponents for fixed diffusion parameters under the stated query model. Supplementary measurements provide a more detailed view of runtime and output sparsity for the source-dependent diffusions (figs.~\siref{fig:SI-runtime-universality} and~\siref{fig:SI-universality}). For personalized PageRank, the sampled-support size also varies with source selection, illustrating the role of the initial condition in the representation produced by sampling (fig.~\siref{fig:SI-query-support}). Together, these experiments illustrate how norm-dependent sampling budgets shape runtime and output sparsity across real and synthetic networks and multiple diffusion models.

\FloatBarrier
\section*{Discussion}\label{sec:discuss}
Computational locality depends on what an approximation must preserve, not solely on how the underlying state is generated. A globally defined diffusion can admit accurate estimation with an expected query budget independent of network size. Such queries may visit widely separated vertices: locality concerns information acquisition rather than spatial confinement. The lower bounds identify two sources of difficulty---resolving many unknown contributions and estimating an aggregate probability precisely. The observation norm determines which requirement dominates, changing the approximation task without changing the underlying dynamics.

This distinction makes the error criterion part of the scientific specification of a network analysis. An
$\ell_1$ guarantee controls the error in the probability mass assigned to any group of vertices, including groups with individually small scores. Higher-order absolute norms permit larger accumulated errors across such groups while allowing sparse approximations. Normalization preserves total mass but does not ensure its accurate allocation among groups. Estimating prominent coordinates and preserving collective contributions therefore impose different information requirements. The choice of norm should follow the observable of interest; computational savings reflect a change in what the approximation is required to preserve.

The optimality of classical endpoint sampling~\cite{avrachenkov2007montecarlo} identifies information acquisition as the central worst-case bottleneck. The estimator matches the linear dependence on network size at fixed, sufficiently small $\ell_1$ tolerance and the optimal accuracy exponents for $p>1$ in the large-graph regime. Distribution learning explains the sampling bounds~\cite{waggoner2015lp}, while our
graph constructions establish that adaptive degree and neighborhood queries cannot improve these worst-case
orders under the stated access model. This distinction between sampling performance and problem complexity
also clarifies why sparse representability does not determine estimation cost. A compact approximation may
require many queries to locate relevant coordinates and estimate their values. Instance-dependent algorithms
should account for both costs, complementing methods for specialized PageRank estimation tasks~\cite{wei2024pprabsolute,wang2024localpagerank}.

The universality theorem extends these information barriers to a broader class of diffusion processes.
Personalized PageRank, heat-kernel PageRank, and fixed-step Markov transitions of length at least two share the same computational boundaries for fixed parameters under the conditions of Theorem~\ref{thm:universality}. Their endpoint representations explain the common upper bounds; the single-source constructions establish matching lower bounds even when the initial state is fully specified. The shared phase diagram thus reflects the estimation problems themselves, rather than merely the use of a common sampler. Diffusion rules and sources determine the endpoint distribution and sampling cost, allowing substantial variation among instances without changing the optimal worst-case accuracy exponents.

\subsection*{Limitations and future directions}
A natural next step is to connect our theory to instance-specific accuracy. Measuring achieved error
at fixed query budgets, together with effective support and tail profiles, would help identify which properties predict practical estimation difficulty. A joint analysis of network size, accuracy, and diffusion parameters would clarify the finite-size crossover and the full accuracy dependence at $p=1$. Repeated estimation offers a further setting in which preprocessing and shared samples may reduce amortized cost across sources or observables. These directions extend the role of the observation criterion from specifying an error guarantee to guiding the design and evaluation of network computation.

\section*{Materials and Methods}\label{sec:methods}

\subsection*{Endpoint generation and access cost}
All estimators use the empirical distribution of independent walk endpoints. An endpoint is generated by drawing a starting vertex from $\mathbf{x}$ and an independent length $L$, then taking $L$ uniformly chosen outgoing transitions. PageRank and PPR use $\Pr(L=k)=\alpha(1-\alpha)^k$, HKPR uses $L\sim\operatorname{Poisson}(\tau)$, and fixed-step diffusion uses $L=\ell$. The geometric law includes zero: termination is tested before each transition. Global PageRank uses an independently uniform starting vertex for every walk. For a single-source estimate, every
walk starts at the same source selected for that trial.

The common procedure records endpoint counts in an initially empty dictionary and divides them by the total number of samples to obtain a normalized sparse vector, with unobserved entries interpreted as zero (algorithm~\siref{algo:si_endpoint}). Without degree caching, one endpoint requires at most one source-sampling call and two forward calls per transition, for an expected cost of at most $1+2\mathbb{E}(L)$. A known point source does not require a sampling call. Query complexity charges oracle access, whereas measured runtime also depends on initialization, storage, and arithmetic.

\subsection*{Sampling budgets and diffusion settings}
The PageRank experiments use $\alpha=0.2$, and the reported single-source fixed-step experiments use $\ell=10$. Norm sweeps use target tolerances $\epsilon\in\{0.01,0.05,0.1\}$, while tolerance-scaling experiments use $p=1.6$, $p=1.8$, and $p=2$. For $p>1$, the recorded norm grid comprises 10 logarithmically spaced values in $[1.5,2]$, followed by $p=2.1,2.2,\ldots,3.0$. The nominal sampling schedules are $\lceil\epsilon^{-p/(p-1)}\rceil$ for $1<p<2$ and $\lceil\epsilon^{-2}\rceil$ for $p\ge2$ (fig.~\siref{fig:SI-query}). These schedules capture the predicted accuracy exponents; sufficient budgets, including the constants that ensure success probability at least $2/3$ on every input, are stated separately (eq.~\siref{eq:si_sufficient_budgets}). Further details on the sampling budgets, the $p=1$ baseline, and the model-specific parameter settings are provided (section~\siref{sec:si_parameters}).

\subsection*{Numerical references and error evaluation}
PageRank reference vectors were computed by power iteration with a stopping tolerance of $10^{-9}$; for a candidate PageRank or PPR reference $\mathbf{z}$ with source distribution $\mathbf{x}$ and residual
$\mathbf{r}=\mathbf{z}-\alpha\mathbf{x}-(1-\alpha)\mathbf{P}\mathbf{z}$,
the $\ell_1$ error is bounded a posteriori by
\begin{equation}\label{eq:methods-reference-certificate}
\|\mathbf{z}-\bm{\pi}_{\mathbf{x}}\|_1
\le \|\mathbf{r}\|_1/\alpha.
\end{equation}
For HKPR, truncating the Poisson expansion after degree $K$ leaves an exact-arithmetic $\ell_1$ error equal to $\Pr\{\operatorname{Poisson}(\tau)>K\}$ before renormalization. For fixed-step diffusion, the reference requires $\ell$ successive matrix--vector products rather than a stationary iteration.

Given a numerical reference $\bm{\mu}^{\mathrm{ref}}$, the evaluated error is $\|\hat{\bm{\mu}}-\bm{\mu}^{\mathrm{ref}}\|_p$, including all coordinates omitted from the sparse estimate. Errors are not
divided by network size or by the reference-vector norm. A reference error of at most $\eta$ changes this measurement by at most $\eta$. The reference is used for evaluation, not supplied to the local estimator or used to select its stopping time.

\subsection*{Effective support and sampled support}
The effective support in Fig.~\ref{fig:main_localization} is computed by sorting the reference coordinates in decreasing order and retaining the smallest prefix whose omitted tail has norm at most $\epsilon$. Retained values are not renormalized. This gives the minimum support in \eqref{eq:effective-support}; for $p=\infty$, it equals the number of coordinates strictly greater than $\epsilon$. The plotted fraction uses $\max\{1,k_p(\epsilon)\}/n$ solely as a display floor. In contrast, sampled support is the number of distinct observed endpoints in the normalized empirical estimator. Its value depends on both the target distribution and the sample count.

\subsection*{Networks and experimental settings}

We use five real-world networks---Facebook, Cora, DBLP, YouTube, and LiveJournal---obtained from the SNAP and KONECT repositories. Their reported sizes range from 4,039 to 4,847,571 vertices and from 88,234 to 68,993,773 edges (table~\siref{tab:SI-datasets}). Facebook and DBLP are undirected, whereas Cora, YouTube, and LiveJournal are directed. Synthetic BA and ER graphs are used to examine network-size dependence. The main BA comparison uses $10^3$--$10^6$ vertices at $\epsilon=0.01$ (Fig.~\ref{fig:runtime_combined}C). Supplementary experiments on both graph families extend the range to $10^2$--$10^6$ vertices at $\epsilon=0.1$ and $0.01$ (figs.~\siref{fig:SI-scaling-BA} and~\siref{fig:SI-scaling-ER}). For each graph, endpoint sampling and numerical reference calculations use the same processed transition matrix.

Each configuration was evaluated in 10 independent trials. For the source-dependent model comparisons, each trial selects a source uniformly and holds it fixed throughout that estimate. The source sensitivity experiment instead compares 10 high-degree sources with 10 uniformly selected sources on DBLP and YouTube at
$\epsilon=0.05$. Source variation and walk-sampling variation are therefore distinct contributions to the reported ranges.
The experiments were implemented in C++ on a Linux server with a 2.0-GHz Intel CPU and 128 GB of memory, using GCC 9.3.0 and \texttt{-O3}. The reported runtime per configuration is the arithmetic mean over 10 trials; the displayed ranges are observed minima and maxima.

\nocite{adell2006exact,yang2025improved}
\bibliographystyle{sciencemag}
\bibliography{references_submission_clean}

\Needspace{10\baselineskip}
\section*{Acknowledgments}
\noindent\textbf{Funding:} No external funding was reported for this work.

\noindent\textbf{Author contributions:} Y.Y., M.L., Y.P., G.W., and R.-H.L. designed the research; Y.Y. and R.-H.L. performed the research; Y.Y. and M.L. analyzed data; Y.Y., Y.P., and R.-H.L. wrote the paper.

\noindent\textbf{Competing interests:} The authors declare no competing interest.

\noindent\textbf{Data, code, and materials availability:} The network datasets are publicly available from \url{https://snap.stanford.edu/data/} and \url{http://konect.cc/networks/}. The source code and supplementary reproducibility materials are available at \url{https://github.com/Ychun-yang/lp_PageRank}. This study did not generate new materials.

\section*{Supplementary Materials}
Supplementary Text (sections S1 to S3)\\
Figs. S1 to S10\\
Table S1\\
Algorithm S1

\clearpage
\endgroup

\appendix
\let\theorem\appendixtheorem
\let\endtheorem\endappendixtheorem
\renewcommand{\thesection}{S\arabic{section}}
\renewcommand{\thesubsection}{\thesection.\arabic{subsection}}
\makeatletter
\@for\appendixcounter:=figure,table,equation,algorithm\do{%
  \setcounter{\appendixcounter}{0}%
  \expandafter\edef\csname the\appendixcounter\endcsname
    {S\noexpand\arabic{\appendixcounter}}%
  \expandafter\edef\csname theH\appendixcounter\endcsname
    {appendix.\noexpand\arabic{\appendixcounter}}%
}
\makeatother

\pagenumbering{arabic}
\renewcommand{\thepage}{S\arabic{page}}
\pdfbookmark[0]{Appendix}{preprint-appendix}
\makeatletter
\renewcommand{\@pnumwidth}{2.5em}
\renewcommand{\@tocrmarg}{3.25em}
\renewcommand*{\l@subsection}{\@dottedtocline{2}{2em}{3em}}
\makeatother

\begin{center}
\section*{Supplementary Materials for\\ \scititle}
Yichun Yang, Meihao Liao, Yueyang Pan, Guoren Wang, and Rong-Hua Li$^{\ast}$\\
\small$^{\ast}$Corresponding author. Email: rhli@bit.edu.cn

\subsubsection*{This PDF file includes:}
Supplementary Text (sections S1 to S3)\\
Figs. S1 to S10\\
Table S1\\
Algorithm S1
\end{center}
\tableofcontents
\bigskip
\clearpage

\section{Supplementary theoretical results}
\label{sec:si_foundations}

We prove the PageRank lower and upper bounds (Theorems~\mainref{thm:lowerbound} and~\mainref{thm:upper_phase}) and then establish universality for random-walk mixtures (Theorem~\mainref{thm:universality}). We use the main-text local query model on simple directed
graphs with positive out-degrees, allowing self-loops. Each degree,
indexed-neighbor, or source-sampling call has unit cost. The lower
bounds also allow incoming-degree and incoming-neighbor queries.
Errors are absolute $\ell_p$ errors, and omitted output coordinates
are zero.

\subsection{Probabilistic preliminaries and expected-cost reductions}
\label{sec:si_randomness}
\label{sec:si_bernoulli}
\label{sec:si_expected_budget_bridge}

\begin{lemma}[Adaptive Bernoulli testing]
\label{lem:si_bernoulli}
Let $0<\delta\le1/4$ and $0<\gamma<1/2$. A randomized adaptive
algorithm that distinguishes independent Bernoulli bits of parameter
$1/2$ from those of parameter $1/2+\delta$, with success at least
$1/2+\gamma$ under either hypothesis, requires at least
$3\gamma^2\delta^{-2}$ bit queries in the worst case.
\end{lemma}
\begin{proof}
Let $\mathsf P_0,\mathsf P_1$ be the transcript laws, including the
algorithm's random seed, for a budget of $R$ queries. A fresh query
reveals one independent bit; repeated queries add no information.
The relative-entropy chain rule therefore gives
\[
D_{\mathrm{KL}}(\mathsf P_0\|\mathsf P_1)
\le -\frac R2\log(1-4\delta^2)\le\frac83 R\delta^2.
\]
The decision event has probabilities differing by at least $2\gamma$.
Pinsker's inequality gives
$4\gamma^2\le d_{\mathrm{TV}}(\mathsf P_0,\mathsf P_1)^2
\le D_{\mathrm{KL}}(\mathsf P_0\|\mathsf P_1)/2$,
which proves the bound.
\end{proof}
The case $\gamma=1/4$ is used for the amplified PageRank test in section~\ref{sec:si_pagerank_lower}. A smaller, fixed positive advantage suffices for the truncated tests in sections~\ref{sec:si_pagerank_lower} and~\ref{sec:si_universality}. Related bounds on total variation between binomial laws are given in ref.~\cite{adell2006exact}.

\begin{yaoprinciple}[Sampling randomness and Yao's principle]
Suppose that under an input distribution $\mathcal D$, every deterministic algorithm making at most $R$ queries succeeds with probability at most $\eta$. Then every randomized algorithm with the same worst-case budget has an input on which it succeeds with probability at most $\eta$.
\end{yaoprinciple}
\begin{proof}
This is the distributional form of Yao's principle (see also theorem 29 in ref.~\cite{yang2025improved}). In the hard families below, uniform-vertex draws and point-source samples are independent of the hidden graph choices. Include their random tapes in the algorithm's seed. Fixing this seed gives a deterministic adaptive algorithm, so averaging the claimed deterministic bound over seeds gives
\[
\mathbb E_{G\sim\mathcal D}\Pr[\text{success on }G]\le\eta.
\]
Some input consequently has success probability at most $\eta$.
\end{proof}

\paragraph*{Expected query cost.}
If an estimator succeeds with probability at least $2/3$ and has expected cost at most $Q$ on every input, stop it after $R=\lceil24(Q+1)\rceil$ queries. Markov's inequality bounds the probability of truncation by $1/24$, leaving success probability at least $5/8$. The two PageRank hidden-bit arguments in section~\ref{sec:si_pagerank_lower} already rule out success at that level for subthreshold worst-case budgets. The coordinate-testing arguments in sections~\ref{sec:si_pagerank_lower} and~\ref{sec:si_universality} bound the further loss from concentration and use Lemma~\ref{lem:si_bernoulli} at a fixed positive advantage. A lower bound on $R$ then gives the same asymptotic lower bound on $Q$.

\subsection{Proof of Theorem 2 (PageRank lower bounds)}
\label{sec:si_pagerank_lower}

We use uniform teleportation with fixed $\alpha\in(0,1)$ and establish the three cases of Theorem~\mainref{thm:lowerbound}. The constructions are illustrated in Fig.~\mainref{fig:lower_bound}; all arguments allow incoming-neighbor access. We first work with worst-case query budgets, then apply the expected-cost reduction in section~\ref{sec:si_randomness}.

\paragraph*{Linear barrier ($p=1$).}
Assume first that $n$ is even and set $m=n/2$. Let $V=\{a_1,b_1,\ldots,a_m,b_m\}$, where pair $(a_i,b_i)$ encodes
a bit $\sigma_i\in\{0,1\}$. If $\sigma_i=0$, include the edges $a_i\to a_i$ and $b_i\to a_i$; if $\sigma_i=1$, include $b_i\to b_i$ and $a_i\to b_i$. Thus, every vertex has out-degree one, and there are no edges between distinct pairs. The algorithm knows the pair partition and both possible constructions, but not the hidden bits.
Fig.~\mainref{fig:lower_bound}A illustrates the construction.

Fix a pair, and let $h_i$ and $\ell_i$ denote its higher- and lower-PageRank vertices, respectively. A walk starting at $h_i$ terminates there with probability one. A walk starting at $\ell_i$ terminates immediately with probability $\alpha$; otherwise, it moves to $h_i$ and remains there until termination. Since the starting vertex is uniform, we obtain
\[
\pi(\ell_i)=\frac{\alpha}{n},
\pi(h_i)=\frac{2-\alpha}{n},
\Delta \triangleq \pi(h_i)-\pi(\ell_i)=\frac{2(1-\alpha)}{n}.
\]
Given an estimate $\hat{\bm{\pi}}$, predict each hidden bit by comparing the two estimated coordinates:
\[
\hat\sigma_i=
\begin{cases}
0, & \hat\pi(a_i)\ge\hat\pi(b_i),\\
1, & \hat\pi(a_i)<\hat\pi(b_i).
\end{cases}
\]
These comparisons are only a decoding step applied to the output; the estimator itself need not make any bit predictions. The following lemma shows that every inaccurate prediction forces a corresponding amount of PageRank error.

\begin{lemma}\label{lem:l1_pair_error}
If $\hat\sigma_i\ne\sigma_i$, pair $i$ contributes at least
$\Delta$ to $\|\hat{\bm{\pi}}-\bm{\pi}\|_1$.
\end{lemma}

\begin{proof}
An incorrect prediction implies
$\hat\pi(h_i)\le\hat\pi(\ell_i)$. Therefore,
\[
\begin{aligned}
&|\hat\pi(h_i)-\pi(h_i)|
 +|\hat\pi(\ell_i)-\pi(\ell_i)|\\
&\qquad\ge
 \pi(h_i)-\hat\pi(h_i)
 +\hat\pi(\ell_i)-\pi(\ell_i)\\
&\qquad\ge\pi(h_i)-\pi(\ell_i)=\Delta.
\end{aligned}
\]
\end{proof}

Let $W=|\{i:\hat\sigma_i\ne\sigma_i\}|$ be the number of incorrect predictions. Summing over these disjoint pairs gives $\|\hat{\bm{\pi}}-\bm{\pi}\|_1\ge W\Delta$. Hence, every estimate with $\ell_1$ error at most $\epsilon$ must satisfy
\[
W\le T_1:=\frac{\epsilon}{\Delta}
=\frac{\epsilon n}{2(1-\alpha)}.
\]
In particular, if $\epsilon\le(1-\alpha)/16$, then $W\le n/32=m/16$. Thus, any successful estimate, regardless of how it was obtained, identifies at least $15m/16$ hidden bits correctly. This is the information requirement imposed by $\ell_1$ accuracy.

Let $\mathcal{D}_1$ be the input distribution obtained by choosing the bits independently and uniformly from $\{0,1\}$. Consider any deterministic adaptive algorithm $A$ that makes at most $Q\le n/4$ local queries on every input. Fix a complete transcript $\tau$ with positive probability under $\mathcal{D}_1$, and let $I(\tau)$ denote the set of queried pairs. Each query touches at most one pair, so
$|I(\tau)|\le Q$, leaving
\[
r \triangleq m-|I(\tau)|\ge n/4
\]
untouched pairs.

\begin{lemma}\label{lem:transcript_independence}
Conditioned on $\tau$, the hidden bits $\{\sigma_j:j\notin I(\tau)\}$ remain independent and uniform on $\{0,1\}$.
\end{lemma}

\begin{proof}
Each pair forms a separate component determined solely by its hidden bit, so a query to pair $i$ returns an answer that depends only on $\sigma_i$. Changing any bits outside $I(\tau)$ therefore leaves all recorded answers unchanged. Since $A$ is deterministic, it then makes the same successive queries and stops at the same point. Thus, the event that $A$ produces transcript $\tau$ depends only on the bits in $I(\tau)$. Conditioning on this event preserves the independent uniform distribution of all remaining bits.
\end{proof}

Conditioned on $\tau$, the algorithm's output, and hence its predictions on untouched pairs, is fixed. By
Lemma~\ref{lem:transcript_independence}, the number of incorrect predictions on these pairs has the conditional distribution $Z_\tau\mid\tau\sim\operatorname{Binomial}(r,1/2).$
Success requires $Z_\tau\le W\le T_1$. For $\epsilon\le(1-\alpha)/16$, $T_1\le\frac{n}{32}\le\frac{r}{8}.$
Since $\mathbb{E}[Z_\tau\mid\tau]=r/2$, the classic Chernoff bound yields
\[
\begin{aligned}
\Pr[A\text{ succeeds}\mid\tau]
&\le\Pr[Z_\tau\le r/8\mid\tau]\\
&\le\exp(-9r/64)
\le\exp(-9n/256).
\end{aligned}
\]
Averaging over all transcripts gives
\[
\Pr_{G\sim\mathcal{D}_1}[A(G)\text{ succeeds}]
\le\exp(-9n/256)<\frac13
\]
for all sufficiently large $n$. This bound holds for every query strategy: after any transcript, the same output must be used for all compatible assignments of the untouched bits, and it can correctly decode all but the allowed number of bits for only an exponentially small fraction of those assignments. Arbitrary computation on the transcript cannot remove this uncertainty.

Applying the Yao reduction in section~\ref{sec:si_randomness} with $\mathcal{D}=\mathcal{D}_1$ and $\eta=1/3$ shows that every
randomized algorithm using at most $n/4$ queries has an input on which its success probability is at most $1/3$. Such an algorithm therefore cannot satisfy the required $2/3$ success guarantee on every input. For odd $n$, use $m=\lfloor n/2\rfloor$ pairs and one dummy vertex with a self-loop. With a query budget of at most $n/8$, at least $n/4$ pairs remain untouched for $n\ge4$, and the same error and concentration bounds apply. Thus $\Omega(n)$ local queries are necessary for all sufficiently large $n$. In-neighbor queries do not change the
argument, since each such query still reveals information about at most one pair. This proves the $p=1$ case of
Theorem~\mainref{thm:lowerbound}.

\paragraph*{Critical regime ($1<p<2$).}
Fix $p\in(1,2)$, write $q=p/(p-1)$, and choose $c_0=c_0(p,\alpha)\in(0,1/2]$ such that
\begin{equation}\label{eq:critical-c0}
\left(\frac{4}{1-\alpha}\right)^p c_0^{p-1}
\le\frac{1}{16}.
\end{equation}
Set $K=\lfloor c_0\epsilon^{-q}\rfloor$ and take $\epsilon$ sufficiently small that $K\ge2$. Under the assumption
$n\ge\epsilon^{-q}$, we have $K\le n/2$ and hence $s=\lfloor n/K\rfloor\ge2$. Construct $K$ vertex-disjoint
components of size $s$, together with $n-Ks$ dummy vertices, each with a self-loop.

Component $i$ contains distinguished vertices $a_i,b_i$ and auxiliary vertices $c_{i,1},\ldots,c_{i,s-2}$. It independently takes one of two types with equal probability. In type 1, $a_i$ has a self-loop, and every other vertex has its unique outgoing edge to $a_i$. In type 2, the roles of $a_i$ and $b_i$ are reversed. Every vertex therefore has out-degree one. The algorithm knows the component partition and both possible constructions, but not the type chosen for each component. Fig.~\mainref{fig:lower_bound}B illustrates the construction.

Let $h_i$ be the self-loop root of component $i$ and $\ell_i$ its other distinguished vertex. A walk starting at $h_i$ terminates there with probability one. A walk starting at any other vertex in the component terminates immediately with probability $\alpha$; otherwise, it moves to $h_i$ and remains there until termination. Thus
\begin{equation}\label{eq:critical-pr-gap}
\begin{aligned}
\pi(h_i)
&=\frac{1+(s-1)(1-\alpha)}{n}
 =\frac{\alpha+s(1-\alpha)}{n},\\
\pi(\ell_i)&=\frac{\alpha}{n}.
\end{aligned}
\end{equation}
The PageRank gap is therefore
\begin{equation}\label{eq:critical-delta}
\Delta:=\pi(h_i)-\pi(\ell_i)
=\frac{s(1-\alpha)}{n}
\ge\frac{1-\alpha}{2K},
\end{equation}
where $s=\lfloor n/K\rfloor\ge n/(2K)$.

Given an estimate $\hat{\bm{\pi}}$, predict type 1 for component $i$ if $\hat\pi(a_i)\ge\hat\pi(b_i)$, and type 2 otherwise. An incorrect prediction implies $\hat\pi(h_i)\le\hat\pi(\ell_i)$, so at least one of the two coordinate errors must be at least $\Delta/2$. Otherwise, both errors would be smaller than $\Delta/2$,
and the estimated high coordinate would remain strictly larger than the estimated low coordinate. If $W$ is the number of incorrectly predicted component types, then
\begin{equation}\label{eq:critical-error-count}
\|\hat{\bm{\pi}}-\bm{\pi}\|_p^p
\ge W\left(\frac{\Delta}{2}\right)^p.
\end{equation}
This inequality explains the choice of scale. Since $\Delta=\Theta(1/K)$, making $\Theta(K)$ incorrect predictions would force an $\ell_p$ error of $\Omega(K^{1/p-1})$. Equating this scale with $\epsilon$ yields
$K=\Theta(\epsilon^{-p/(p-1)})$. The sufficiently small constant $c_0$ ensures that accuracy at this scale allows only a small fraction of incorrect predictions.

More precisely, every successful estimate must satisfy
\[
W\le\left(\frac{2\epsilon}{\Delta}\right)^p
\le\left(\frac{4\epsilon K}{1-\alpha}\right)^p.
\]
Since $K\le c_0\epsilon^{-q}$ and $q(p-1)=p$,
\eqref{eq:critical-c0} gives
\begin{equation}\label{eq:critical-few-errors}
\begin{aligned}
W
&\le K\left(\frac{4}{1-\alpha}\right)^p
       \epsilon^pK^{p-1}\\
&\le K\left(\frac{4}{1-\alpha}\right)^p
       c_0^{p-1}
\le\frac{K}{16}.
\end{aligned}
\end{equation}
Thus, an $\ell_p$-accurate estimate must correctly identify the types of at least $15K/16$ components.
Let $\mathcal{D}_p$ be the distribution induced by the independent, uniformly chosen component types, and consider any deterministic adaptive algorithm $A$ making at most $K/2$ queries. Fix a complete transcript $\tau$ of positive probability, and let $I(\tau)$ be the set of queried non-dummy components. Since each query touches at most one component, at least
\[
r \triangleq K-|I(\tau)|\ge K/2
\]
components remain untouched.

The argument of Lemma~\ref{lem:transcript_independence} applies without change: altering the types of untouched components leaves all recorded answers, and hence the algorithm's successive queries and stopping decision, unchanged. Therefore, their types remain independent and uniformly distributed conditional on $\tau$. Since the algorithm's predictions are fixed by $\tau$, the number of incorrect predictions on untouched components satisfies $Z_\tau\mid\tau\sim\operatorname{Binomial}(r,1/2).$ By \eqref{eq:critical-few-errors}, success requires $Z_\tau\le W\le\frac{K}{16}\le\frac{r}{8}.$ Therefore, the classic Chernoff bound gives
\[
\begin{aligned}
\Pr_{\mathcal{D}_p}[A\text{ succeeds}\mid\tau]
&\le\Pr[Z_\tau\le r/8\mid\tau]\\
&\le\exp(-9r/64)
\le\exp(-9K/128).
\end{aligned}
\]
Averaging over $\tau$ yields
\[
\Pr_{G\sim\mathcal{D}_p}[A(G)\text{ succeeds}]
\le\exp(-9K/128)<\frac13
\]
for sufficiently small $\epsilon$. Thus, every deterministic adaptive algorithm with this budget leaves too many component types unresolved to meet the accuracy requirement. The argument uses only what can be learned from its queries and therefore applies regardless of how it computes its output.

By the Yao reduction in section~\ref{sec:si_randomness}, every randomized algorithm with the same budget has an input on which its success probability is at most $1/3$. An estimator satisfying the required $2/3$ guarantee on every input must therefore use $\Omega(K)$ queries in the worst case. Since $K=\Theta(\epsilon^{-q})$ for sufficiently small $\epsilon$,
\[
Q=\Omega(K)
 =\Omega\!\left(\epsilon^{-p/(p-1)}\right).
\]
In-neighbor queries again reveal information about at most one component's type. This proves the $1<p<2$
case of Theorem~\mainref{thm:lowerbound}.

\paragraph*{Localized plateau ($p\ge2$).}
Set $m=\lfloor(n-1)/2\rfloor$. Define two graph distributions, $\mathcal{G}_1$ and $\mathcal{G}_2$, on
a common vertex set consisting of a distinguished vertex $x$, two disjoint sets
\[
U=\{u_1,\ldots,u_m\},
\qquad
V=\{v_1,\ldots,v_m\},
\]
and $n-(2m+1)$ dummy vertices. Fix the perfect matching $\{\{u_i,v_i\}:i\in[m]\}$ between $U$ and $V$, and include $u_i\to x$ for every $i$.

The distributions differ only in the independently chosen orientations of the matching edges and the resulting self-loops. Orient the $i$th matching edge as $v_i\to u_i$ with probability $1/2$ under $\mathcal{G}_1$ and $1/2+\delta$ under $\mathcal{G}_2$; otherwise, orient it as $u_i\to v_i$. Add a self-loop to every vertex with no outgoing edge. In particular, $x$ and all dummy vertices have self-loops. Every vertex has out-degree at most two. Fig.~\mainref{fig:lower_bound}C illustrates the construction.

The two orientations send different amounts of random-walk mass to $x$: an edge $v_i\to u_i$ creates the path $v_i\to u_i\to x$, whereas an edge $u_i\to v_i$ diverts part of the mass to the absorbing vertex $v_i$. The common vertex $x$ therefore combines the effects of all matching edges into one coordinate. The next lemma quantifies the resulting mean separation and concentration.

\begin{lemma}\label{lem:l2_lower_bound}
For $n\ge4$, define $\kappa_\alpha \triangleq {(1-\alpha)(3-2\alpha)}/{2}.$ For $G_j\sim\mathcal{G}_j$, let $\bm{\pi}_j$ be its PageRank vector and let $\mu_j=\mathbb{E}[\pi_j(x)]$.
Then
\begin{equation}\label{eq:p2-mean-gap}
D \triangleq \mu_2-\mu_1
=\kappa_\alpha\frac{m}{n}\delta
=\Theta(\delta).
\end{equation}
Moreover, for each $j\in\{1,2\}$,
\begin{equation}\label{eq:p2-concentration}
\Pr\!\left[|\pi_j(x)-\mu_j|>\frac{D}{4}\right]
\le2\exp(-m\delta^2/8).
\end{equation}
For independent draws from the two distributions,
$
\frac{D}{2}\le\pi_2(x)-\pi_1(x)\le\frac{3D}{2}
$
with probability at least $1-4\exp(-m\delta^2/8)$.
\end{lemma}

\begin{proof}
For a graph from either distribution, let
\[
B_i=\mathbf{1}\{v_i\to u_i\},
\qquad
S=\sum_{i=1}^{m}B_i.
\]
The mean of $S$ is $m/2$ under $\mathcal{G}_1$ and $(1/2+\delta)m$ under $\mathcal{G}_2$. Write $\mathbf{P}$ for the transition matrix, using column probability vectors, and $\mathbf{u}=\mathbf{1}/n$
for the uniform starting distribution. If $B_i=0$, vertex $u_i$ has two outgoing edges, to $x$ and $v_i$,
and the walk chooses each with probability $1/2$. If $B_i=1$, the directed path is $v_i\to u_i\to x$.
Since $x$ has a self-loop, a walk that reaches it remains there. Counting the contributions from each matched pair gives
\[
(\mathbf{P}\mathbf{u})(x)
=\frac{1}{n}+\frac{m}{2n}+\frac{S}{2n},
\]
and
\[
(\mathbf{P}^{2}\mathbf{u})(x)
=\frac{1}{n}+\frac{m}{2n}+\frac{3S}{2n}.
\]
After two steps, every walk has reached an absorbing self-loop vertex: $x$, a vertex $v_i$ with $B_i=0$,
or a dummy vertex. Therefore,
\[
(\mathbf{P}^{k}\mathbf{u})(x)
=(\mathbf{P}^{2}\mathbf{u})(x)
\qquad\text{for all }k\ge2.
\]
Substituting into the PageRank series yields the exact expression
\begin{equation}\label{eq:p2-pagerank-affine}
\begin{aligned}
\pi(x)
&=\alpha\sum_{k=0}^{\infty}
(1-\alpha)^k(\mathbf{P}^{k}\mathbf{u})(x)\\
&=\frac{\alpha}{n}
+\alpha(1-\alpha)
 \left(\frac{1}{n}+\frac{m}{2n}+\frac{S}{2n}\right)\\
&\quad +(1-\alpha)^2
 \left(\frac{1}{n}+\frac{m}{2n}+\frac{3S}{2n}\right)\\
&=\frac{1}{n}+\frac{(1-\alpha)m}{2n}
+\kappa_\alpha\frac{S}{n}.
\end{aligned}
\end{equation}
Thus, $\pi(x)$ is an affine function of the number of matching edges oriented from $V$ to $U$. Taking expectations under the two distributions gives
$
\mu_2-\mu_1=\kappa_\alpha\frac{\delta m}{n},
$
which proves \eqref{eq:p2-mean-gap}.

For either distribution, \eqref{eq:p2-pagerank-affine} also implies
$
|\pi(x)-\mathbb{E}[\pi(x)]|
=\frac{\kappa_\alpha}{n}|S-\mathbb{E}[S]|.
$
Hoeffding's inequality therefore gives
\[
\begin{aligned}
\Pr\!\left[|\pi(x)-\mathbb{E}[\pi(x)]|>\frac{D}{4}\right]
&=\Pr\!\left[|S-\mathbb{E}[S]|>\frac{\delta m}{4}\right]\\
&\le2\exp(-m\delta^2/8).
\end{aligned}
\]
This proves \eqref{eq:p2-concentration}. A union bound for the two graphs establishes the final claim.
\end{proof}

We now reduce Bernoulli testing to PageRank approximation. Suppose a randomized algorithm $A$ makes at most $Q$ local queries and, on every input graph, returns an estimate satisfying
$
\|\hat{\bm{\pi}}-\bm{\pi}\|_p\le\epsilon
$
with probability at least $2/3$. Since
$
|\hat\pi(x)-\pi(x)|
\le\|\hat{\bm{\pi}}-\bm{\pi}\|_p,
$
the same success guarantee holds for the coordinate at $x$. This necessary condition follows from the error guarantee alone: it applies to every estimator, whether or not it explicitly uses $x$ or attempts to infer matching-edge orientations.

Choose $\delta=\frac{32\epsilon}{\kappa_\alpha},$
and take $\epsilon$ sufficiently small that $\delta\le1/4$. For $n\ge4$, $m/n\ge1/4$, and hence
$D=\kappa_\alpha\frac{m}{n}\delta\ge8\epsilon.$
Run $A$ independently an odd number $L$ of times on the same input graph, and let $\tilde\pi(x)$ be the median of its estimates of $\pi(x)$. Each run is accurate at $x$ with probability at least $2/3$, and a strict majority of accurate runs guarantees an accurate median. Hoeffding's inequality gives, for every fixed input graph,
\[
\Pr\!\left[|\tilde\pi(x)-\pi(x)|>\epsilon\right]
\le\exp(-L/18).
\]
Taking a fixed odd $L\ge43$ makes this probability at most $1/10$, using $LQ=O(Q)$ local queries.

Compare $\tilde\pi(x)$ with the fixed threshold
$
t=\frac{\mu_1+\mu_2}{2}.
$
Both means are known functions of $n$, $\alpha$, and $\delta$ by \eqref{eq:p2-pagerank-affine}, so this threshold requires no graph queries.
Output $\mathcal{G}_1$ if $\tilde\pi(x)<t$, and $\mathcal{G}_2$ otherwise. Whenever both the estimation and concentration events hold,
\[
|\tilde\pi(x)-\mu_j|
\le\epsilon+\frac{D}{4}
\le\frac{3D}{8}<\frac{D}{2},
\]
thus the test identifies the correct distribution. Its success probability is at least
$
\frac{9}{10}-2\exp(-m\delta^2/8)
>\frac34
$
provided $m\delta^2\ge8\log20$. Because $m\ge n/4$ and $\delta=\Theta_\alpha(\epsilon)$,
this condition holds whenever $n\ge C_\alpha\epsilon^{-2}$ for a sufficiently large constant $C_\alpha$.

To simulate graph access, a degree or neighbor query at $u_i$ or $v_i$ can be answered using only $B_i$; queries at $x$ or a dummy vertex require no orientation bits. In particular, the incoming neighbors
of $x$ are always $U\cup\{x\}$, independently of the matching-edge orientations. Use a fixed ordering of
vertex labels to order each adjacency list. Every local graph query can then be simulated with at most one query to the Bernoulli sequence, even when in-neighbor access is available. The simulation supplies exactly the answers that $A$ would receive on the encoded graph, including when its next query depends on previous answers. It therefore preserves the behavior and success guarantee of any adaptive estimator.

Consequently, any PageRank estimator with query budget $Q$ and success probability at least $2/3$ on every graph yields a Bernoulli tester using at most $LQ=O(Q)$ queries. The tester identifies whether the common Bernoulli parameter is $1/2$ or $1/2+\delta$, with success probability greater than $3/4$ for each of the two parameter values. Lemma~\ref{lem:si_bernoulli}, applied with $\gamma=1/4$, gives
\[
LQ=\Omega(\delta^{-2}),
\qquad
Q=\Omega(\epsilon^{-2}),
\]
since $L$ is constant and $\delta=\Theta_\alpha(\epsilon)$. An estimator violating this bound therefore produces a tester forbidden by the lemma. Hence, every estimator with a smaller worst-case query budget must fail to meet the required success guarantee on at least one input graph. This proves the $p\ge2$ case for worst-case query budgets.

For worst-case expected budgets, truncate one run as in section~\ref{sec:si_randomness}. With $m\delta^2\ge8\log48$ (by increasing $C_\alpha$ if needed), \eqref{eq:p2-concentration} bounds the additional failure probability by $1/24$, so the same threshold test succeeds with probability at least $5/8-1/24=7/12$. Lemma~\ref{lem:si_bernoulli} with the weaker advantage $\gamma=1/24$ is sufficient and gives the same $\Omega(\epsilon^{-2})$ bound on the truncated budget, and hence on worst-case expected query cost.

\subsection{Endpoint sampler and proof of Theorem 3 (PageRank upper bounds)}
\label{sec:si_pagerank_upper}
\label{sec:si_universal_upper}

The argument applies to any random-walk mixture as in main-text eq.~\mainref{eq:linear-diffusion}, with an exactly samplable source and length law, and $C_{\mathbf w}=1+\mathbb E L<\infty$. It does not require positive probability of taking two or more steps.

Draw a starting vertex from $\mathbf x$ and an independent length
$L\sim\mathbf w$, then take $L$ transitions. The endpoint has
distribution $\bm\mu=\bm\mu_{G,\mathbf x}$. Independent repetitions
therefore give the empirical estimator in
algorithm~\ref{algo:si_endpoint}, extending the classical PageRank
endpoint sampler~\cite{avrachenkov2007montecarlo}. A sparse dictionary avoids initializing an
$n$-entry output array.

\begin{algorithm}[htbp]
\caption{Empirical endpoint estimator for a random-walk mixture}
\label{algo:si_endpoint}
\begin{algorithmic}[1]
\Require Forward graph oracles, source sampler for $\mathbf x$, length law
$\mathbf w$, integer sample count $t\ge1$
\Ensure Normalized sparse estimate $\hat{\bm\mu}$
\State Initialize an empty integer-count dictionary $H$
\For{$j=1,\ldots,t$}
  \State Draw $u\sim\mathbf x$ and $L\sim\mathbf w$ independently
  \For{$k=1,\ldots,L$}
    \State $d\gets\operatorname{OutDegree}(u)$
    \State Draw $a$ uniformly from $\{1,\ldots,d\}$
    \State $u\gets\operatorname{OutNbr}(u,a)$
  \EndFor
  \State $H[u]\gets H[u]+1$ (a missing key initially has value zero)
\EndFor
\State \Return $\hat\mu(v)=H[v]/t$ for stored keys; zero otherwise
\end{algorithmic}
\end{algorithm}

At most one source-sampling call and two forward calls per transition
are needed. Thus each sample has expected cost at most
$1+2\mathbb EL=O(C_{\mathbf w})$. For $t$ independent endpoints,
let $N_v$ be the number equal to $v$. Then
$N_v\sim\operatorname{Binomial}(t,\mu(v))$ and
$\hat\mu(v)=N_v/t$.

For $1<p<2$, separate coordinates at the threshold $1/t$.
When $\mu(v)\le1/t$, the integer-valued count satisfies
$N_v^p\le N_v^2$ and $\mathbb EN_v^2\le2t\mu(v)$, so
\[
\mathbb E|\hat\mu(v)-\mu(v)|^p
\le2^{p-1}\bigl(t^{-p}\mathbb EN_v^p+\mu(v)^p\bigr)
\le3\cdot2^{p-1}\mu(v)t^{1-p}.
\]
When $\mu(v)>1/t$, the variance bound and Lyapunov's inequality give
\[
\mathbb E|\hat\mu(v)-\mu(v)|^p
\le\left(\frac{\mu(v)(1-\mu(v))}{t}\right)^{p/2}
\le t^{-p/2}\mu(v)^{p/2}
\le\mu(v)t^{1-p}.
\]
The last step uses $p/2-1<0$. Summing and using
$\sum_v\mu(v)=1$ proves the dimension-free bound
\begin{equation}\label{eq:si_univ_p_moment}
\mathbb E\|\hat{\bm\mu}-\bm\mu\|_p^p\le C_p t^{1-p},
\qquad C_p=3\cdot2^{p-1}.
\end{equation}
For $2\le p\le\infty$, use $\|z\|_p\le\|z\|_2$ and
\begin{equation}\label{eq:si_univ_l2_moment}
\mathbb E\|\hat{\bm\mu}-\bm\mu\|_2^2
=\sum_v\frac{\mu(v)(1-\mu(v))}{t}
=\frac{1-\|\bm\mu\|_2^2}{t}\le\frac1t.
\end{equation}
For $p=1$, Cauchy--Schwarz yields
\begin{equation}\label{eq:si_univ_l1_moment}
\mathbb E\|\hat{\bm\mu}-\bm\mu\|_1
\le\sum_v\sqrt{\frac{\mu(v)(1-\mu(v))}{t}}
\le\sqrt{\frac nt}.
\end{equation}
Markov's inequality applied to these moments gives success
probability at least $2/3$ with the sufficient budgets
\begin{equation}\label{eq:si_sufficient_budgets}
t_{\mathrm{suff}}=
\begin{cases}
\lceil9n\epsilon^{-2}\rceil,&p=1,\\[2pt]
\left\lceil(3C_p)^{1/(p-1)}\epsilon^{-p/(p-1)}\right\rceil,
 &1<p<2,\\[2pt]
\lceil3\epsilon^{-2}\rceil,&2\le p\le\infty.
\end{cases}
\end{equation}
Multiplying by $O(C_{\mathbf w})$ proves the stated upper bounds
for $0<\epsilon\le1$. In particular, the $\ell_1$ cost is
$O(n)$ at fixed tolerance and fixed $\mathbf w$.

\paragraph*{Specialization to PageRank.}
For $\mathbf x=\mathbf 1/n$ and $w_k=\alpha(1-\alpha)^k$, the mixture is exactly $\bm\pi$ and $C_{\mathbf w}=1/\alpha$. Thus the budgets in \eqref{eq:si_sufficient_budgets}, multiplied by the expected cost $O(1/\alpha)$ per endpoint, give Theorem~\mainref{thm:upper_phase} and the standard $p=1$ bound stated before it.

\subsection{Proof of Theorem 4 (Universality for random-walk mixtures)}
\label{sec:si_universality}
\label{sec:si_univ_statement}

We prove Theorem~\mainref{thm:universality} by combining a
common endpoint estimator with two single-source lower-bound constructions.
Let
$\mathbf w=(w_k)_{k\ge0}$ be a known, exactly samplable probability
law, fixed independently of $n$ and $\epsilon$, with
\begin{equation}\label{eq:si_univ_parameters}
\bm\mu_{G,\mathbf x}=\sum_{k\ge0}w_k\mathbf P^k\mathbf x,
\qquad C_{\mathbf w}=1+\sum_{k\ge0}kw_k<\infty,
\qquad \beta=\sum_{k\ge2}w_k>0.
\end{equation}
The source $\mathbf x$ is sampled exactly at unit cost, or is a known
point source. Sampling the known length law uses no graph queries.

\begin{theorem}[Universality for random-walk mixtures]
\label{thm:si_universality}
For the graph class above, let $Q_{p,\mathbf{w}}^*(n,\epsilon)$ denote
the minimum worst-case expected query cost of estimation with
per-input success probability at least $2/3$. At any fixed
$0<\epsilon_0\le\beta/16$,
$Q_{1,\mathbf{w}}^*(n,\epsilon_0)=\Theta(n)$ for sufficiently large $n$.
For fixed $1<p\le\infty$, sufficiently small $\epsilon>0$, and
$n\ge A_{p,\mathbf w}f_p(\epsilon)$,
\[
Q_{p,\mathbf{w}}^*(n,\epsilon)=\Theta_{p,\mathbf w}(f_p(\epsilon)),
\qquad f_p(\epsilon)=
\begin{cases}
\epsilon^{-p/(p-1)},&1<p<2,\\
\epsilon^{-2},&2\le p\le\infty.
\end{cases}
\]
The upper bounds use forward access and hold for every samplable
source. The lower bounds hold for a known point source on graphs
with $O(n)$ edges, even with reverse access and known edge count.
\end{theorem}

The upper bounds follow from the sampler and budgets in section~\ref{sec:si_pagerank_upper}. We now prove the matching lower bounds for known point sources.

\paragraph*{Hidden-root construction: $p=1$ and $1<p<2$.}
\label{sec:si_univ_roots}

Let $K\ge1$ and $n\ge1+3K$. Introduce a source $s$ and, for each
$i\in[K]$, an entry $c_i$ and two roots $a_i,b_i$. Add all
$s\to c_i$ edges and a self-loop at each root. An independent
hidden bit $\sigma_i$ specifies $c_i\to a_i$ if $\sigma_i=0$
and $c_i\to b_i$ otherwise. Add $n-(1+3K)$ isolated self-loop
vertices. The source, labels, group partition, and both local
possibilities may be revealed at no cost. The total edge count is
$4K+n-(1+3K)=n+K-1$, independent of the hidden choices.

At length zero a walk from $s$ is at $s$; at length one it is
uniform on the entries; at every length at least two it is at
each group's selected root with probability $1/K$. Hence
\begin{equation}\label{eq:si_root_mass}
\begin{aligned}
\mu(s)&=w_0,\qquad \mu(c_i)=w_1/K,\\
(\mu(a_i),\mu(b_i))&=
\begin{cases}
(\beta/K,0),&\sigma_i=0,\\
(0,\beta/K),&\sigma_i=1.
\end{cases}
\end{aligned}
\end{equation}
Padding coordinates vanish. The gap between candidate roots is
exactly $\Delta=\beta/K$ for every length law satisfying
\eqref{eq:si_univ_parameters}.

\paragraph*{Accuracy forces recovery of hidden choices.}
Given any real output vector, decode $\sigma_i=0$ when
$\hat\mu(a_i)\ge\hat\mu(b_i)$ and $\sigma_i=1$ otherwise.
Let $h_i$ be the selected root and $\ell_i$ the other root. A
wrong choice implies $\hat\mu(h_i)\le\hat\mu(\ell_i)$, so
\[
\begin{aligned}
&|\hat\mu(h_i)-\mu(h_i)|+|\hat\mu(\ell_i)-\mu(\ell_i)|\\
&\quad\ge\mu(h_i)-\hat\mu(h_i)+\hat\mu(\ell_i)-\mu(\ell_i)
\ge\Delta.
\end{aligned}
\]
At least one error is therefore at least $\Delta/2$. If $W$
choices are wrong, the disjoint root pairs imply
\begin{equation}\label{eq:si_root_error}
\|\hat{\bm\mu}-\bm\mu\|_1\ge W\beta/K,
\qquad
\|\hat{\bm\mu}-\bm\mu\|_p^p
\ge W\left(\frac{\beta}{2K}\right)^p\quad(1<p<2).
\end{equation}

\paragraph*{A local query reveals at most one choice.}
The outgoing list of $c_i$ depends only on $\sigma_i$. Incoming
degrees and lists of $a_i,b_i$ also depend only on $\sigma_i$:
a root's incoming neighbors are itself and, if selected, $c_i$.
All other degree and neighbor queries are bit-independent. With
fixed label-sorted list orders, every forward or reverse query is
therefore simulated using at most one hidden bit. The known total
edge count and uniform vertex samples reveal no bits.

Choose the bits independently and uniformly. After fixing the random
seed and conditioning on a transcript of at most $K/2$ queries,
at least $r\ge K/2$ bits remain independent fair coins: changing
them changes none of the answers or the output. The number of errors
on these bits is $Z\sim\operatorname{Binomial}(r,1/2)$. If success
requires $W\le K/16$, then
\begin{equation}\label{eq:si_root_chernoff}
\Pr[\text{success}\mid\text{transcript}]
\le\Pr[Z\le r/8]\le e^{-9r/64}\le e^{-9K/128}.
\end{equation}
Averaging over transcripts and seeds preserves this bound, which
is below $5/8$ for sufficiently large $K$.

\paragraph*{The linear regime.}
For $p=1$, take $K=\lfloor(n-1)/3\rfloor$ and fix
$0<\epsilon_0\le\beta/16$. \eqref{eq:si_root_error}
forces $W\le\epsilon_0K/\beta\le K/16$. Apply the preceding
argument to the truncated estimator from
section~\ref{sec:si_randomness}. Its budget must satisfy
$R>K/2$, so $Q=\Omega(K)=\Omega(n)$. Together with the upper
bound, this proves the fixed-tolerance $\Theta(n)$ statement.

\paragraph*{The critical regime.}
For fixed $1<p<2$, write $q=p/(p-1)$ and choose a positive
constant $c=c(p,\mathbf w)$ such that
\[
(2/\beta)^p c^{p-1}\le1/16.
\]
Set $K=\lfloor c\epsilon^{-q}\rfloor$ and take $\epsilon$
sufficiently small. When $n\ge1+3K$, the construction is available,
and any $\epsilon$-accurate estimate satisfies
\[
\begin{aligned}
W&\le(2\epsilon K/\beta)^p
 =K(2/\beta)^p\epsilon^pK^{p-1}\\
 &\le K(2/\beta)^pc^{p-1}\le K/16,
\end{aligned}
\]
because $q(p-1)=p$. Thus $R>K/2$ and
$Q=\Omega_{p,\mathbf w}(\epsilon^{-p/(p-1)})$.
For $0<\epsilon\le1$, the sufficient size condition
$n\ge(1+3c)\epsilon^{-q}$ ensures $n\ge1+3K$.

\paragraph*{Hidden-bias construction: $p\ge2$.}
\label{sec:si_univ_bias}

For $p\ge2$, one coordinate suffices to encode a difficult testing
problem. Let $m=\lfloor(n-3)/2\rfloor\ge1$. Use a source $s$,
vertices $c_i,d_i$ for $i\in[m]$, and absorbing vertices $h_0,h_1$.
For a bit vector $\mathbf b\in\{0,1\}^m$, add
\begin{equation}\label{eq:si_compensated_edges}
s\to c_i,\qquad c_i\to h_{b_i},\qquad d_i\to h_{1-b_i},
\qquad i\in[m],
\end{equation}
with a self-loop at each $h_j$. Add
$r_0=n-(2m+3)\in\{0,1\}$ isolated self-loop vertices.
The $d_i$ vertices are unreachable from $s$ and serve only to
balance the structural information exposed by reverse queries.
Writing $S=\sum_i b_i$, the endpoint probabilities are exactly
\begin{equation}\label{eq:si_bias_mass}
\begin{aligned}
\mu(s)&=w_0,& \mu(c_i)&=w_1/m,& \mu(d_i)&=0,\\
\mu(h_1)&=\beta S/m,&
\mu(h_0)&=\beta(1-S/m).
\end{aligned}
\end{equation}
All padding coordinates vanish.

\paragraph*{Exact simulation of forward and reverse access.}
Each pair $(c_i,d_i)$ contributes one incoming edge to each
absorbing vertex, independently of $b_i$. Thus
\begin{equation}\label{eq:si_fixed_degrees}
d^-(h_0)=d^-(h_1)=m+1,
\qquad |E|=3m+2+r_0=n+m-1.
\end{equation}
Incoming degrees are zero at $s,d_i$, one at $c_i$, and one
at a padding vertex. Out-degrees are $m$ at $s$ and one elsewhere.
Every degree and the total edge count are bit-independent.

Choose the fixed label order
\[
s<c_1<d_1<c_2<d_2<\cdots<c_m<d_m<h_0<h_1,
\]
placing any padding labels last, and sort lists by label. For
either $j\in\{0,1\}$, the incoming list of $h_j$ has
\begin{equation}\label{eq:si_incoming_slots}
\operatorname{InNbr}(h_j,i)=
\begin{cases}
c_i,&b_i=j,\\
d_i,&b_i\ne j,
\end{cases}
\qquad i\in[m],
\end{equation}
followed by its self-loop at slot $m+1$. An incoming-neighbor
query therefore needs only $b_i$. Outgoing-neighbor queries at
$c_i,d_i$ also need only $b_i$; all remaining calls use no bit.
Thus every forward or reverse query can be simulated with at most
one bit query, and the degrees and edge count reveal no bias.

\paragraph*{Reduction to testing.}
Under $H_0$, let the bits be independent with parameter $1/2$;
under $H_1$, use parameter $1/2+\delta$, where
$\delta=8\epsilon/\beta\le1/4$. The means of $\mu(h_1)$ are
$\nu_0=\beta/2$ and $\nu_1=\beta(1/2+\delta)$, separated by
$D=\beta\delta=8\epsilon$. Hoeffding's inequality gives
\begin{equation}\label{eq:si_bias_concentration}
\Pr[|\mu(h_1)-\nu_j|>D/4]\le2e^{-m\delta^2/8}.
\end{equation}
An $\epsilon$-accurate vector in any $\ell_p$ norm has
$|\hat\mu(h_1)-\mu(h_1)|\le\epsilon$. On the concentration event,
$|\hat\mu(h_1)-\nu_j|\le3D/8$, so comparing the estimate to
$(\nu_0+\nu_1)/2$ identifies the hypothesis. For
$m\delta^2$ above a fixed constant, the concentration failure is
at most $1/12$; the truncated estimator therefore induces a tester
with success at least $5/8-1/12=13/24$. Lemma~\ref{lem:si_bernoulli}
and the oracle simulation imply $R=\Omega(\delta^{-2})$, hence
$Q=\Omega_{\mathbf w}(\epsilon^{-2})$. Since $m\ge n/4$ for $n\ge8$,
a sufficiently large constant in $n\ge A_{p,\mathbf w}\epsilon^{-2}$
ensures concentration. Together with the upper bounds and hidden-root
construction, this proves Theorem~\ref{thm:si_universality}.

\paragraph*{Diffusion parameters.}
Walk-length laws for PPR~\cite{jeh2003,andersen2006},
HKPR~\cite{chung2007,kloster2014}, and fixed-step diffusion:
\begin{center}
\small
\setlength{\tabcolsep}{6pt}
\renewcommand{\arraystretch}{1.16}
\begin{tabular}{lccc}
\toprule
Model & $w_k$ & $C_{\mathbf w}$ & $\beta$\\
\midrule
PPR & $\alpha(1-\alpha)^k$ & $1/\alpha$ & $(1-\alpha)^2$\\
HKPR & $e^{-\tau}\tau^k/k!$ & $1+\tau$ & $1-e^{-\tau}(1+\tau)$\\
$\ell$-step & $\mathbf1\{k=\ell\}$ & $1+\ell$ & $1$\\
\bottomrule
\end{tabular}
\end{center}
The conditions hold for fixed $0<\alpha<1$, $\tau>0$, and
$\ell\ge2$, respectively.

\begin{remark}
The graph class permits unbounded maximum degree. The hard instances
are sparse, but their source degrees grow with $K$ or $m$.
Both this freedom and $\beta>0$ matter: in a graph of bounded maximum
out-degree, all two-step probabilities from a known source can be computed with constantly
many queries. For a one-step walk on a simple graph, enumerating
$\min\{d,\lceil1/\epsilon\rceil\}$ of the source's $d$ neighbors and
returning their uniform distribution gives $\ell_\infty$ error at
most $\epsilon$ in $O(1+\epsilon^{-1})$ queries.
\end{remark}
\FloatBarrier

\section{Experimental setup and implementation}
\label{sec:si_computational_methods}

\subsection{Datasets}
\label{sec:si_data}

Table~\ref{tab:SI-datasets} lists the five real-world networks from
SNAP and KONECT. Undirected edges support transitions in both
directions and are counted once in the table. The synthetic
experiments use Barab\'asi--Albert (BA) preferential-attachment
graphs~\cite{barabasi1999emergence} and Erd\H{o}s--R\'enyi (ER) random
graphs, with nominal edge scaling $m\sim n\log n$ and
$n\in\{10^2,10^3,10^4,10^5,10^6\}$.

\begin{table}[htbp]
\centering
\caption{Dataset statistics. Synthetic rows give the nominal edge scaling.}
\label{tab:SI-datasets}
\small
\setlength{\tabcolsep}{6pt}
\renewcommand{\arraystretch}{1.16}
\begin{tabular}{lrrrl}
\toprule
Dataset & $n$ (vertices) & $m$ (edges) & $m/n$ & Type\\
\midrule
Facebook & 4,039 & 88,234 & 21.85 & Undirected\\
Cora & 23,166 & 91,500 & 3.95 & Directed\\
DBLP & 317,080 & 1,049,866 & 3.31 & Undirected\\
YouTube & 1,138,499 & 4,942,297 & 4.34 & Directed\\
LiveJournal & 4,847,571 & 68,993,773 & 14.23 & Directed\\
ER (nominal) & $10^2$--$10^6$ & $n\log n$ & $\log n$ & Undirected\\
BA (nominal) & $10^2$--$10^6$ & $n\log n$ & $\log n$ & Undirected\\
\bottomrule
\end{tabular}
\end{table}
\clearpage

\subsection{Parameters, sampling, and timing}
\label{sec:si_parameters}
\label{sec:si_budgets}

PageRank and PPR use teleportation probability $\alpha=0.2$;
HKPR uses Poisson mean $\tau=5$; fixed-step diffusion uses
$\ell=10$. Norm sweeps use $\epsilon\in\{0.1,0.05,0.01\}$,
10 logarithmically spaced norms from $1.5$ to $2$, followed by
$2.1,2.2,\ldots,3.0$, with a separate $p=1$ baseline.
Tolerance-scaling plots use $p=1.6,1.8,2$; size-scaling plots
use $p=1,1.6,1.8$ at $\epsilon=0.1,0.01$.

To examine the predicted accuracy exponents, the $p>1$ norm sweeps
use algorithm~\ref{algo:si_endpoint} with unit-multiplier budgets
\begin{equation}\label{eq:si_plotted_budgets}
t(p,\epsilon)=
\begin{cases}
\lceil\epsilon^{-p/(p-1)}\rceil,&1<p<2,\\
\lceil\epsilon^{-2}\rceil,&p\ge2.
\end{cases}
\end{equation}
The sufficient budgets for the theoretical $2/3$ guarantee are
in \eqref{eq:si_sufficient_budgets}. The separate $p=1$ baseline
counts scale as $\Theta(n\epsilon^{-2})$ (approximately
$4n\epsilon^{-2}$ at the displayed points), reflecting the
linear dependence on graph size at fixed tolerance.
Sampled support is the number of distinct endpoints,
$H_t=|\{U_1,\ldots,U_t\}|\le\min\{n,t\}$; the effective support
in main-text Fig.~\mainref{fig:main_localization} instead measures
the smallest support achieving a specified approximation error.

For global PageRank, each walk starts from an independently uniform
vertex. For PPR, HKPR, and fixed-step diffusion, one uniformly chosen
source is held fixed within each trial. Configurations use 10 trials,
with base seed \texttt{20260723} for the $p>1$ norm sweeps. The
source-selection comparison uses 10 high-degree and 10 uniformly
chosen vertices on each of DBLP and YouTube, at $p=1.5$ and $p=2$.

The implementation uses C++, GCC 9.3.0 with \texttt{-O3}, and a
Linux server with a 2.0-GHz Intel CPU and 128 GB memory. Timings
cover endpoint sampling and support recording, with graph loading
excluded. Runtimes are arithmetic means over 10 trials; intervals
show their minimum and maximum. Main-text
Fig.~\mainref{fig:runtime_combined}A reports the median and
interquartile range of the five per-dataset mean curves. Panel D
uses DBLP at $\epsilon=0.05$ and divides each model's mean runtime
by its own value at $p=1.5$. The power-method comparison is the
separate $\ell_2$ experiment in fig.~\ref{fig:SI-baseline}.
\FloatBarrier

\section{Additional experimental results}
\label{sec:si_experiments}

\subsection{Per-dataset runtime and sampled support}
\label{sec:si_exp_runtime}
\label{sec:si_exp_support}
\label{sec:si_exp_budgets}

\begin{figure}[!htbp]
\centering
\includegraphics[width=0.92\textwidth]{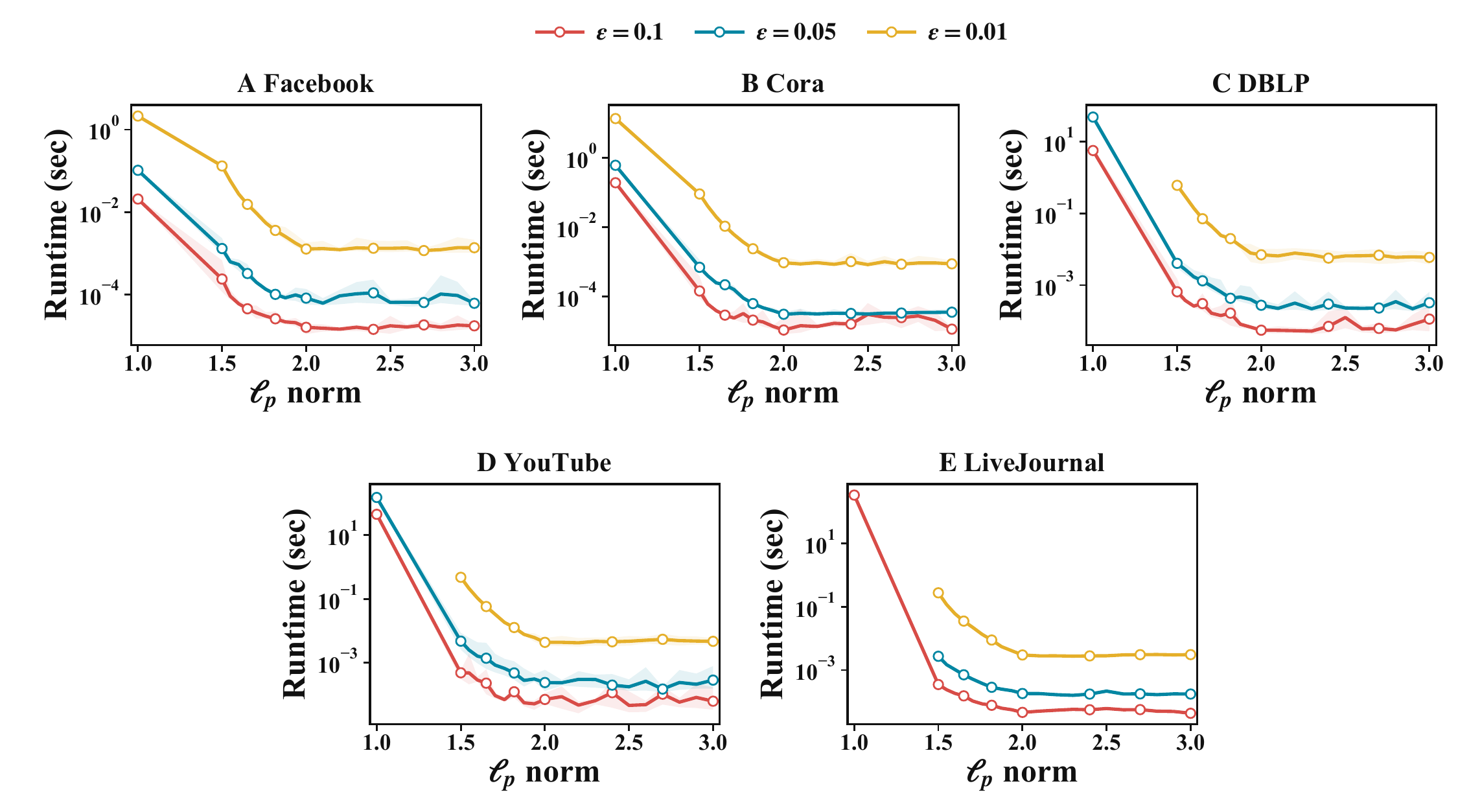}
\caption{Runtime versus $p$ on Facebook~(A), Cora~(B), DBLP~(C),
YouTube~(D), and LiveJournal~(E), for $\epsilon=0.1,0.05,0.01$.
Each curve shows mean runtime over 10 trials. The critical decrease
and localized plateau occur across datasets of different sizes. These curves underlie
main-text Fig.~\mainref{fig:runtime_combined}A.}
\label{fig:SI-runtime-datasets}
\end{figure}

\begin{figure}[!htbp]
\centering
\includegraphics[width=0.90\textwidth]{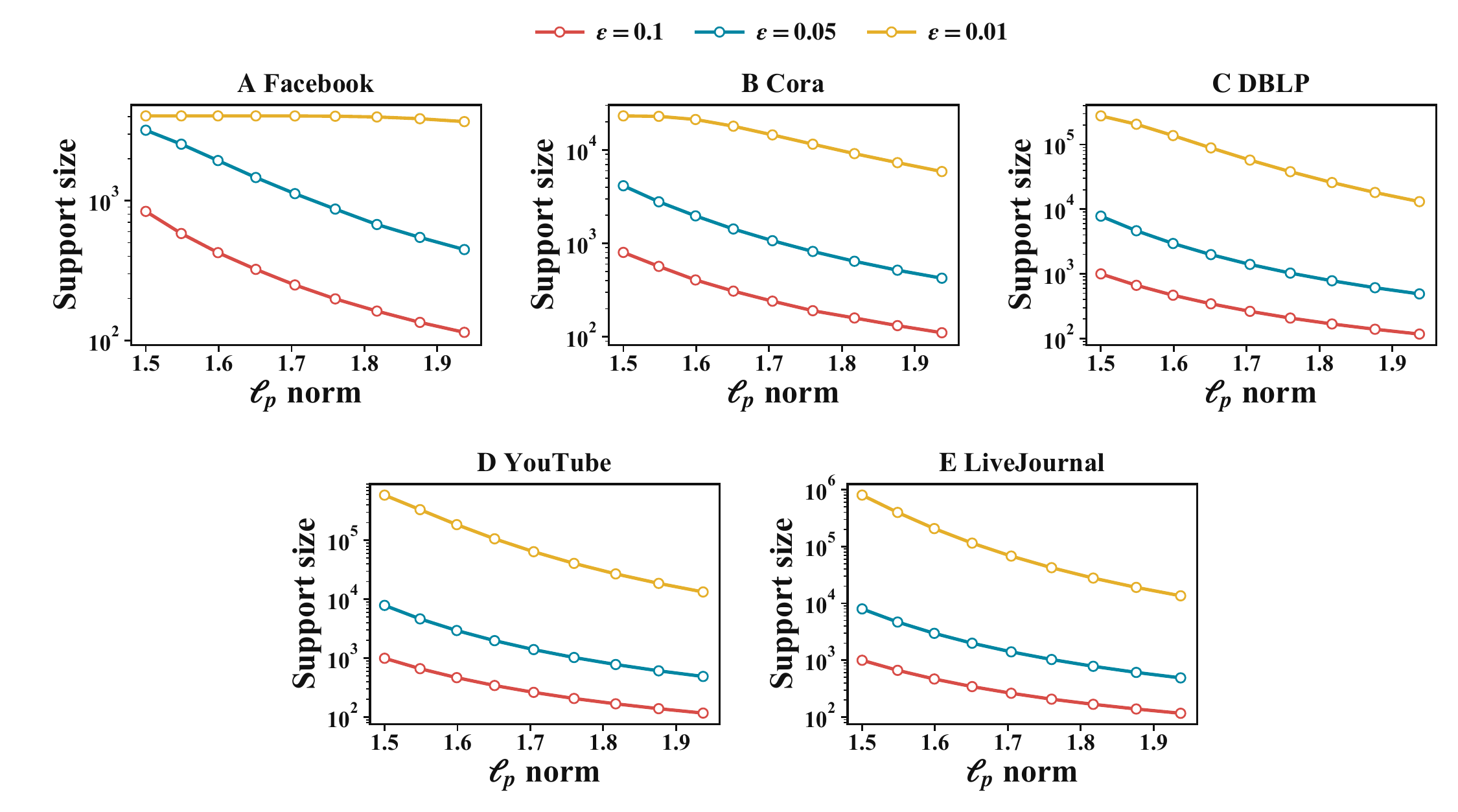}
\caption{Sampled support in the critical regime $1.5\le p<2$ on
Facebook~(A), Cora~(B), DBLP~(C), YouTube~(D), and LiveJournal~(E).
Larger budgets reveal more distinct endpoints, with finite-size
saturation most visible on Facebook.}
\label{fig:SI-support}
\end{figure}

\begin{figure}[!htbp]
\centering
\includegraphics[width=0.82\textwidth]{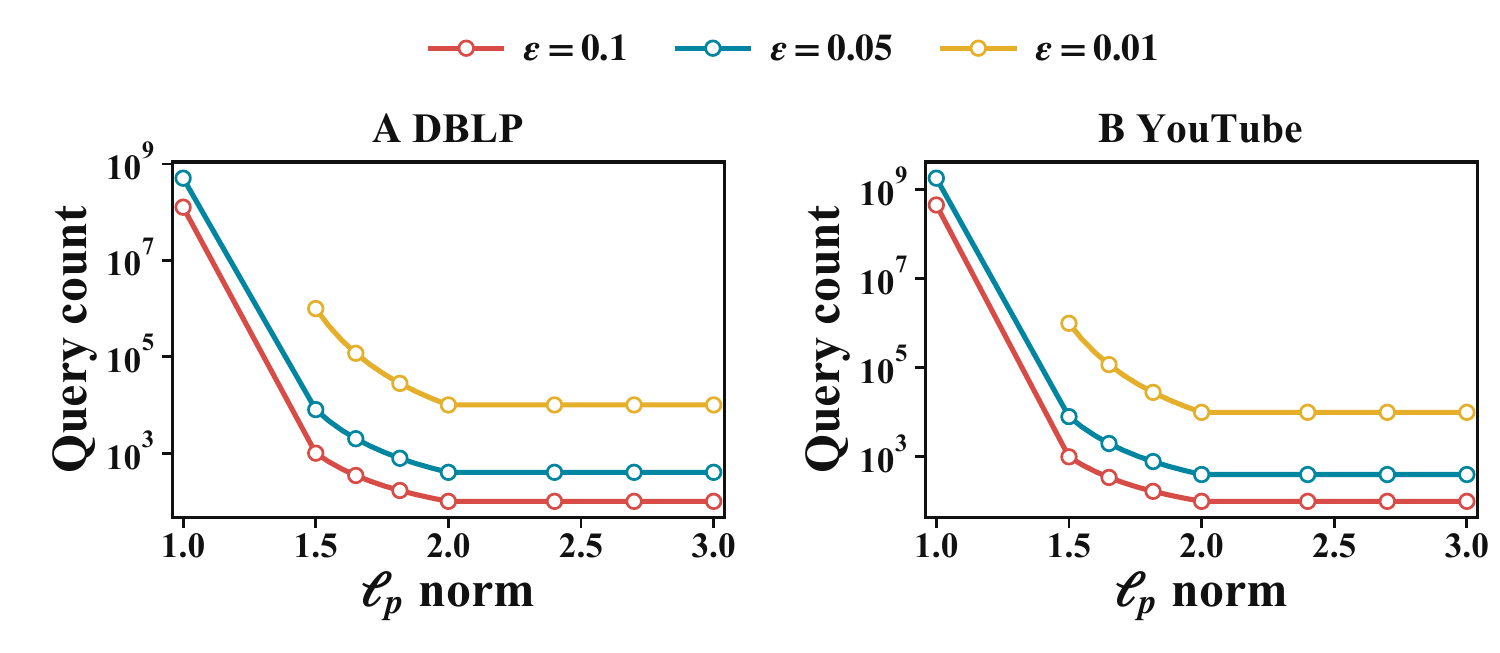}
\caption{Sampling budgets on DBLP~(A) and YouTube~(B).
For $p>1$, the curves are computed from
\eqref{eq:si_plotted_budgets}, illustrating the critical decrease and
the $p\ge2$ plateau. The axis labeled ``Query count'' displays
endpoint-sample budgets for $p>1$; the separate $p=1$ baseline
counts scale as $\Theta(n\epsilon^{-2})$.}
\label{fig:SI-query}
\end{figure}

Fig.~\ref{fig:SI-runtime-datasets} gives the individual runtime
curves underlying main-text Fig.~\mainref{fig:runtime_combined}A.
All five datasets show a sharp decrease through $1<p<2$ and a
plateau for $p\ge2$. Fig.~\ref{fig:SI-support} shows the accompanying
change in sampled support: the smaller Facebook graph approaches
full coverage as the budget grows, while large networks retain
many unobserved vertices. Fig.~\ref{fig:SI-query} shows the
prescribed sampling workload responsible for the norm dependence.

\clearpage
\FloatBarrier

\clearpage
\FloatBarrier

\clearpage
\FloatBarrier

\subsection{Scaling with target accuracy and network size}
\label{sec:si_exp_accuracy}
\label{sec:si_exp_size}

\begin{figure}[!htbp]
\centering
\includegraphics[width=0.82\textwidth]{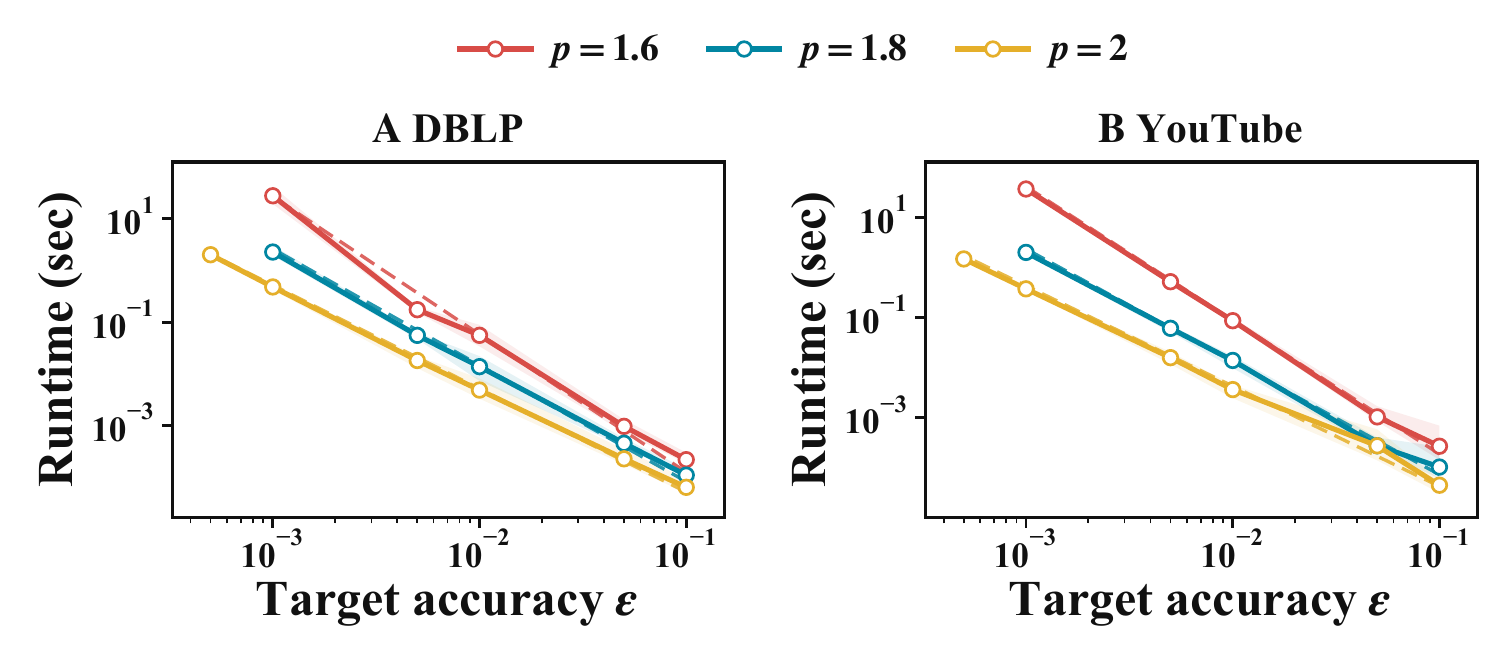}
\caption{Runtime versus target tolerance $\epsilon$ on DBLP~(A) and
YouTube~(B). Dashed lines show the reference exponents $8/3$, $9/4$,
and $2$ for $p=1.6$, $1.8$, and $2$, respectively. The DBLP
comparison appears in main-text Fig.~\mainref{fig:runtime_combined}B.}
\label{fig:SI-runtime-eps}
\end{figure}

Fig.~\ref{fig:SI-runtime-eps} compares runtime with the accuracy
exponents $8/3$, $9/4$, and $2$ for $p=1.6$, $1.8$, and $2$.
The DBLP and YouTube curves follow the corresponding trends over
the plotted ranges, showing how execution time scales with the
sampling workload as the target tolerance decreases.

\clearpage
\FloatBarrier

\begin{figure}[!htbp]
\centering
\includegraphics[width=0.82\textwidth]{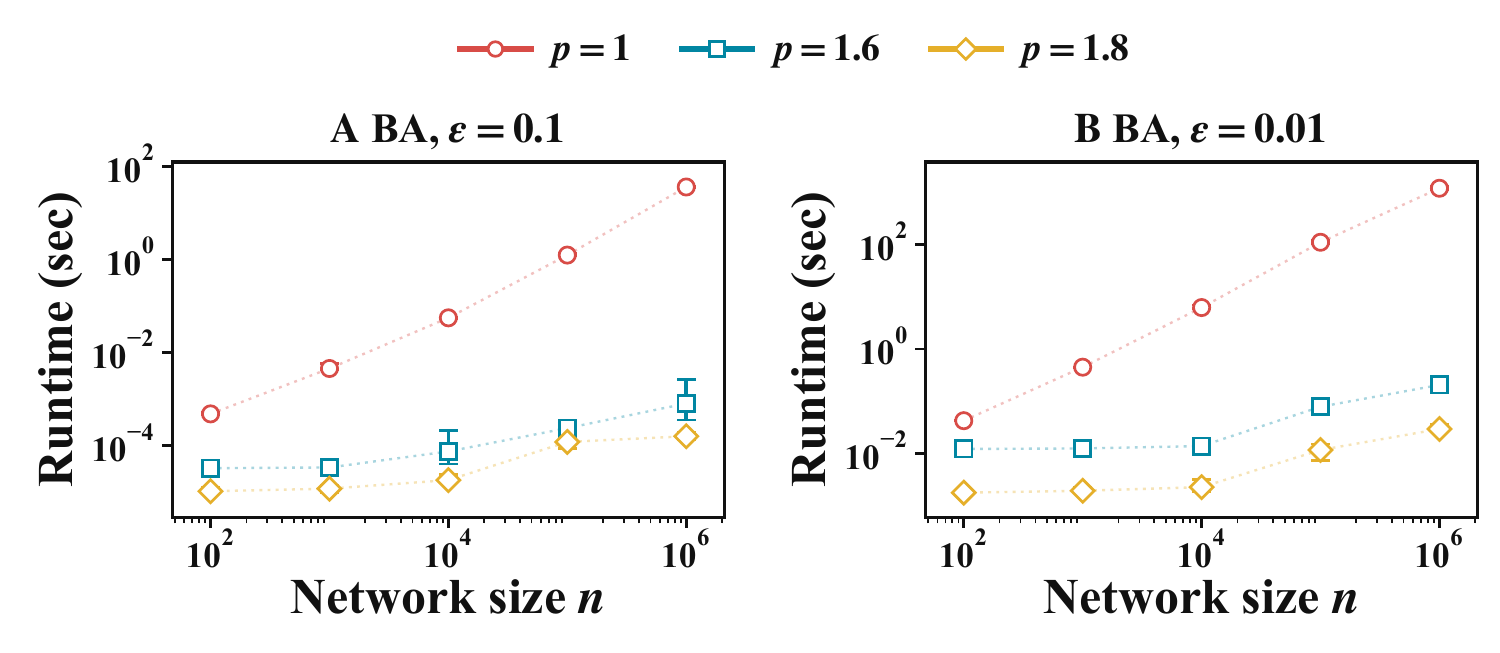}
\caption{Runtime versus network size on BA graphs for $p=1,1.6,1.8$
at $\epsilon=0.1$~(A) and $\epsilon=0.01$~(B). Points show
mean runtimes, intervals show minimum--maximum ranges, and dotted
lines guide the eye. Panel B extends the $10^3$--$10^6$
range shown in main-text Fig.~\mainref{fig:runtime_combined}C
to include $n=10^2$.}
\label{fig:SI-scaling-BA}
\end{figure}

\begin{figure}[!htbp]
\centering
\includegraphics[width=0.82\textwidth]{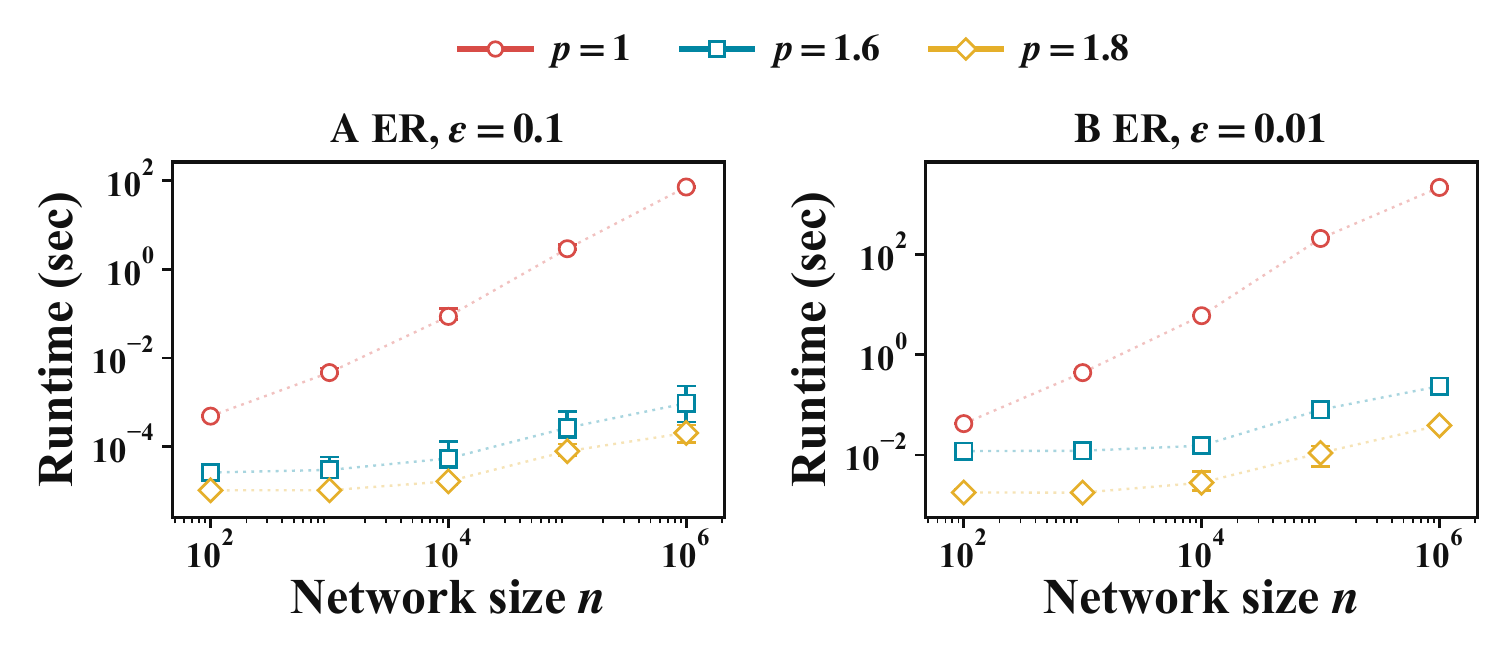}
\caption{Runtime versus network size on ER graphs at
$\epsilon=0.1$~(A) and $\epsilon=0.01$~(B), using the same
norms and summary conventions as fig.~\ref{fig:SI-scaling-BA}.
The weak size dependence for $p>1$ also occurs in this second
graph family.}
\label{fig:SI-scaling-ER}
\end{figure}

Figs.~\ref{fig:SI-scaling-BA} and~\ref{fig:SI-scaling-ER} vary
network size from $10^2$ to $10^6$ at two tolerances. On both
synthetic graph families, the $p=1$ runtime grows approximately
linearly, while the $p>1$ curves have much weaker size dependence.
The contrast persists under the nominal $n\log n$ edge scaling,
consistent with an accuracy-dependent sampling budget for $p>1$.

\clearpage
\FloatBarrier

\clearpage
\FloatBarrier

\subsection{Global baseline and diffusion-model comparisons}
\label{sec:si_exp_baseline}
\label{sec:si_exp_models}
\label{sec:si_exp_sources}

\begin{figure}[!htbp]
\centering
\includegraphics[width=0.82\textwidth]{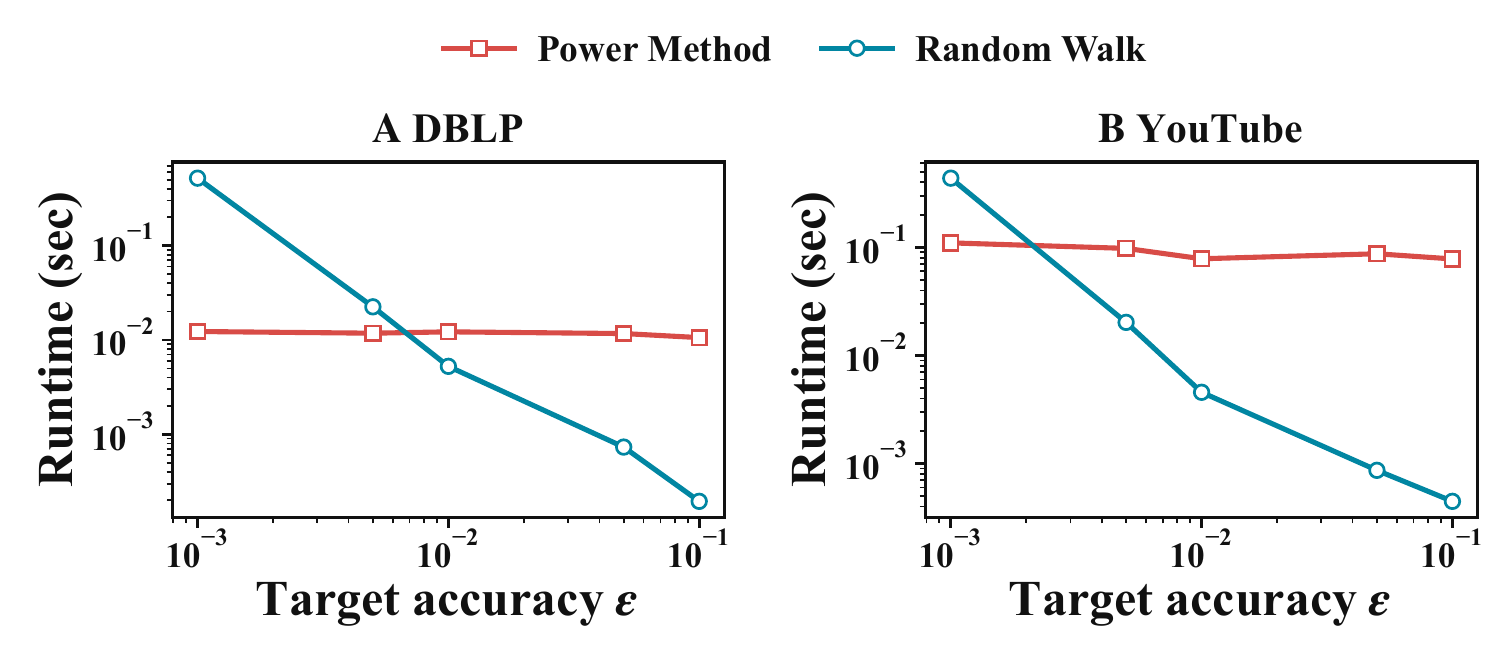}
\caption{Runtime of endpoint sampling and the power method on
DBLP~(A) and YouTube~(B) in the $\ell_2$ comparison. The sampling
advantage at moderate tolerances narrows as the target tolerance decreases.}
\label{fig:SI-baseline}
\end{figure}

Fig.~\ref{fig:SI-baseline} compares endpoint sampling with the
power method on DBLP and YouTube under $\ell_2$ error. Sampling
is faster at moderate tolerances, while its cost rises as the
tolerance decreases and eventually exceeds the global baseline.
This crossover illustrates the accuracy range in which local
sampling provides the larger runtime benefit.

\clearpage
\FloatBarrier

\begin{figure}[!htbp]
\centering
\includegraphics[width=0.82\textwidth]{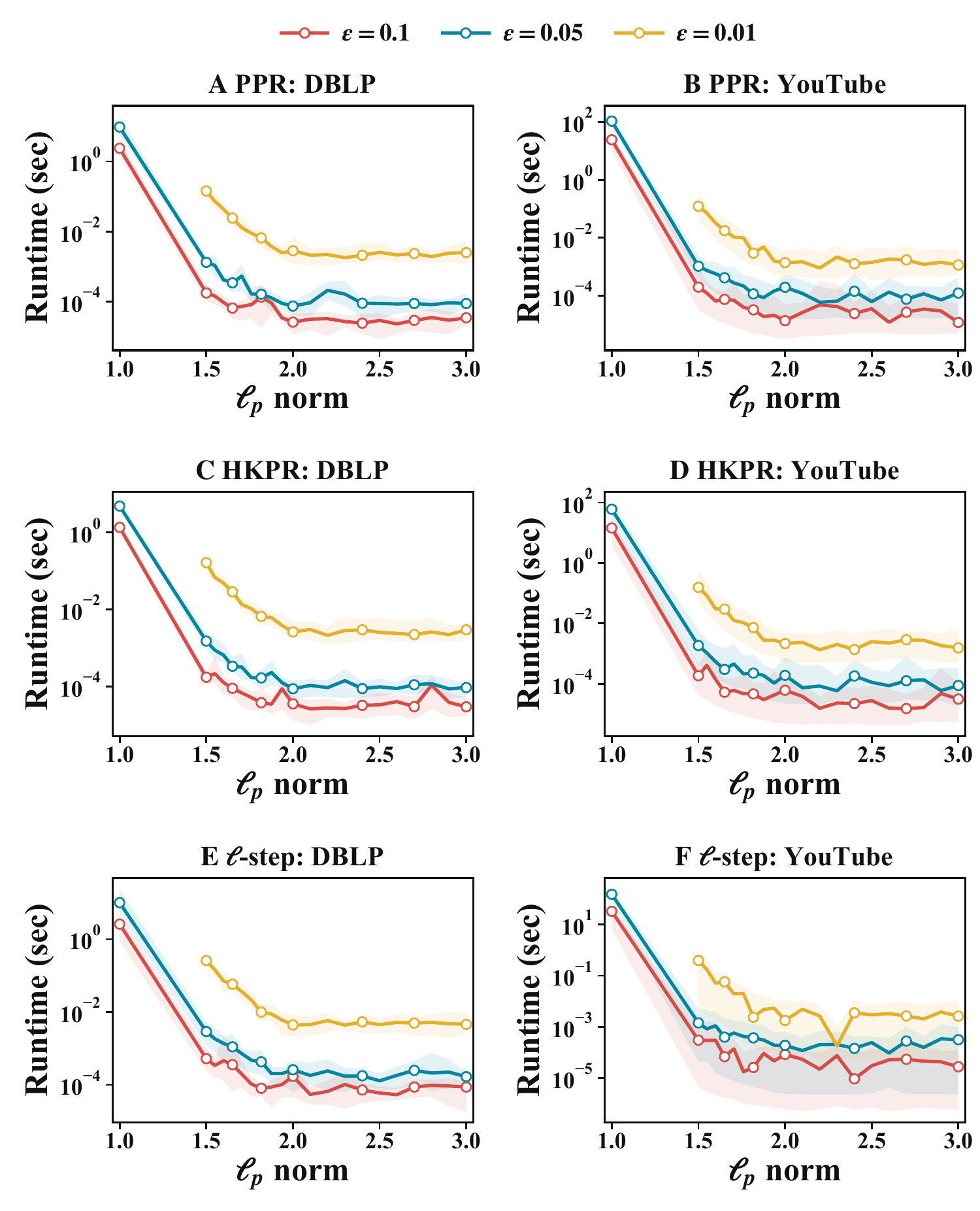}
\caption{Runtime versus $p$ for PPR~(A and B), HKPR~(C and D), and
fixed-step diffusion~(E and F) on DBLP~(A, C, and E) and
YouTube~(B, D, and F), for $\epsilon=0.1,0.05,0.01$. Parameters are
$\alpha=0.2$, $\tau=5$, and $\ell=10$. These unnormalized curves
complement main-text Fig.~\mainref{fig:runtime_combined}D.}
\label{fig:SI-runtime-universality}
\end{figure}

\begin{figure}[!htbp]
\centering
\includegraphics[width=0.82\textwidth]{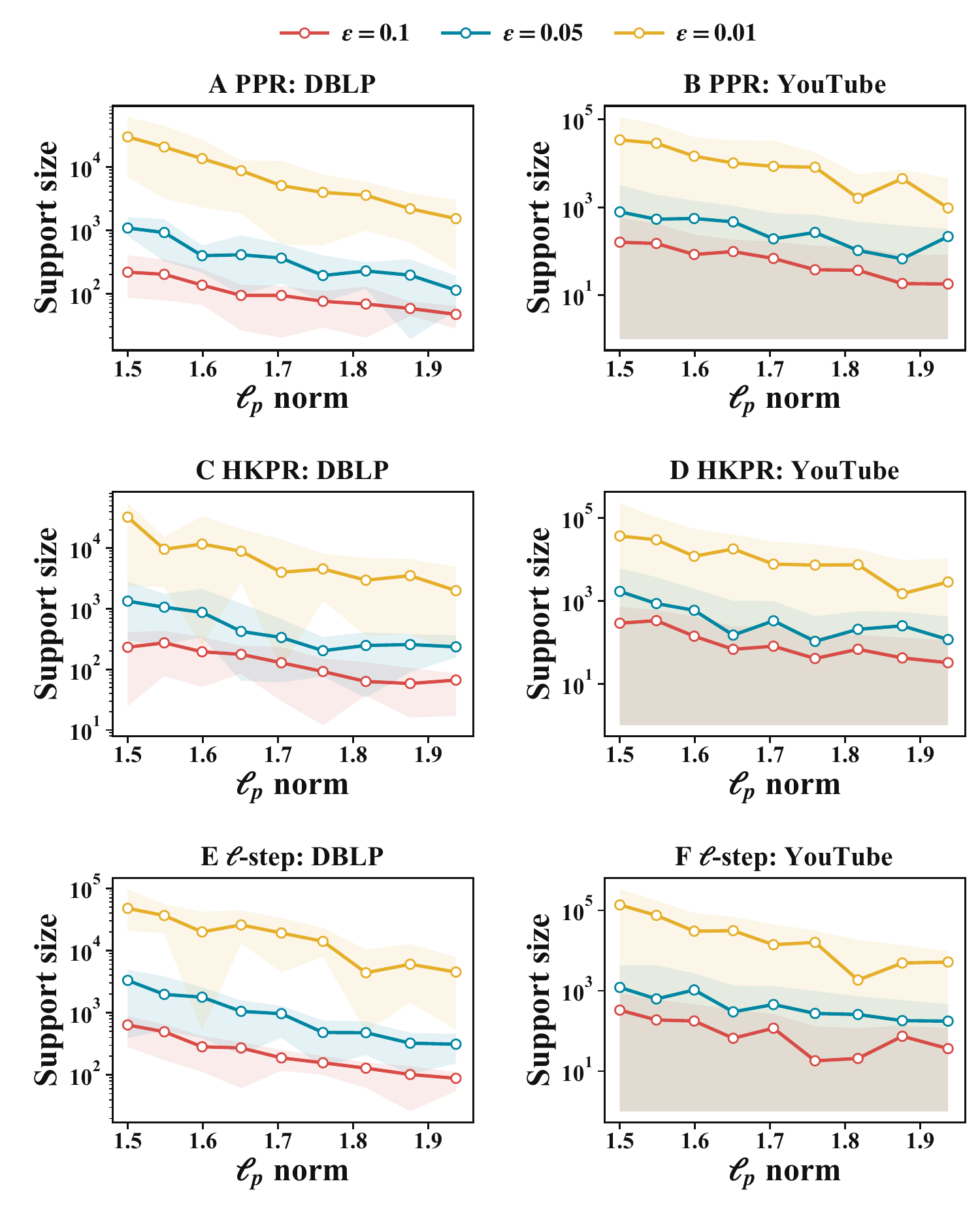}
\caption{Sampled support for PPR~(A and B), HKPR~(C and D), and
fixed-step diffusion~(E and F) on DBLP~(A, C, and E) and
YouTube~(B, D, and F). Curves count distinct observed endpoints;
trial ranges reflect source and walk variation. Runtimes appear
in fig.~\ref{fig:SI-runtime-universality}.}
\label{fig:SI-universality}
\end{figure}

Fig.~\ref{fig:SI-runtime-universality} reports the PPR, HKPR, and
fixed-step runtime curves before the normalization used in
main-text Fig.~\mainref{fig:runtime_combined}D. Each model shows
the critical decrease and plateau, with model-specific runtime
levels arising from the walk lengths and endpoint distributions.
Fig.~\ref{fig:SI-universality} gives their sampled supports;
trial ranges include variation in both source selection and walks.

\clearpage
\FloatBarrier

\clearpage
\FloatBarrier

\begin{figure}[!htbp]
\centering
\includegraphics[width=0.82\textwidth]{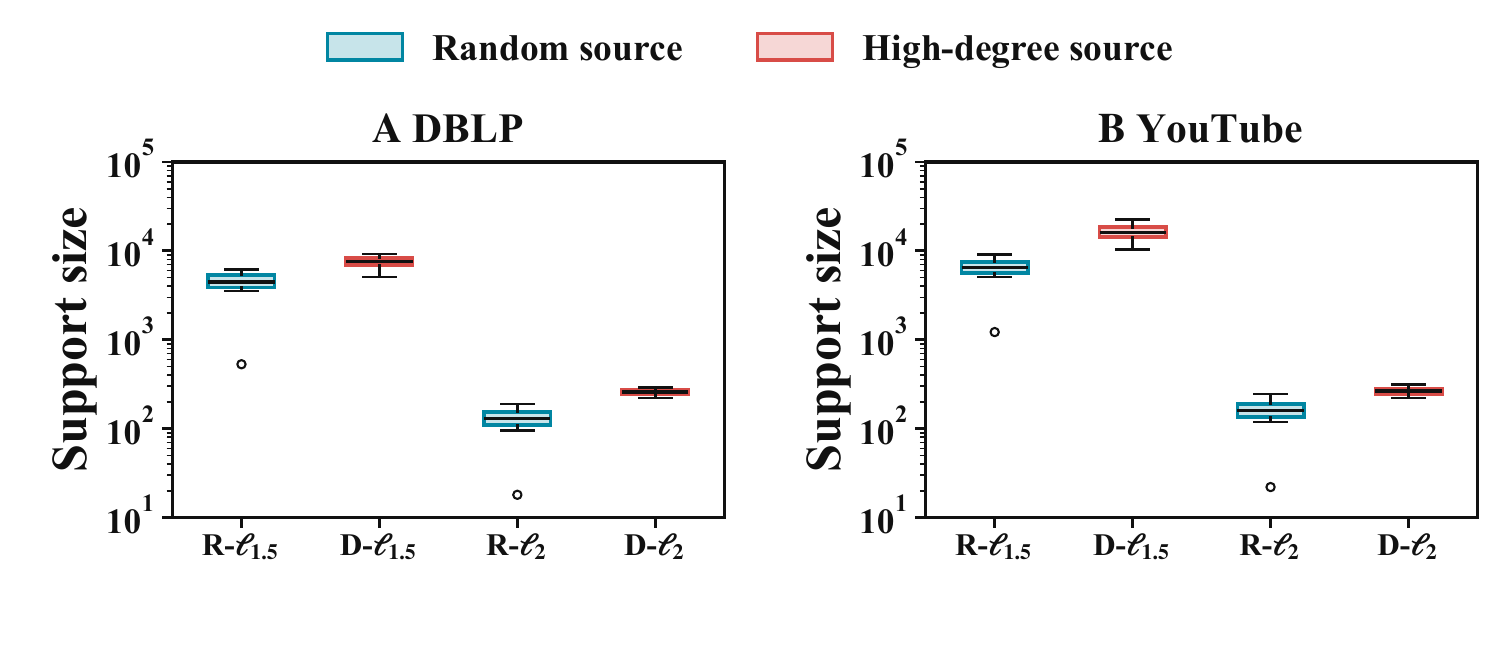}
\caption{Sampled PPR support for high-degree and uniformly selected
sources on DBLP~(A) and YouTube~(B), at $p=1.5$ and $p=2$. Each group
contains 10 source vertices.}
\label{fig:SI-query-support}
\end{figure}

Fig.~\ref{fig:SI-query-support} compares PPR support sizes for
high-degree and uniformly chosen sources. The high-degree group
has larger sampled supports on both networks at $p=1.5$ and $p=2$,
showing how source choice affects the number of distinct endpoints
observed under the same norm regime.

\clearpage
\FloatBarrier

\end{document}